%% file: paper.tex
\pdfoutput=1
\documentclass[twocolumn]{aastex631}
\makeatletter
\long\def\frontmatter@title@above{\vspace*{-\headsep}\vspace*{\headheight}\par\vspace*{-\baselineskip}\vspace*{0.625in}}
\makeatother
\usepackage{amsmath}
\input{numbers}

\shorttitle{A hot young star orbiting a probable black hole}
\shortauthors{Mathur}
\newcommand{\msun}{M_\odot}
\newcommand{\kms}{\mathrm{km\,s^{-1}}}
\newcommand{\gaia}{\textit{Gaia}}
\newcommand{\bhoi}{Gaia-BHOI-059}

\begin{document}

\title{Gaia-BHOI-059: A Hot Young Star Orbiting a Probable 8.5-Solar-Mass Black Hole}

\author{Varun Mathur}
\affiliation{Independent researcher; \url{https://x.com/varun_mathur}}
\begin{abstract}
\gaia\ DR4 astrometry shows that the B6\,V star \bhoi\ orbits an unseen companion, most likely a black hole, every \Porb\,d. If the companion is dark and the host is on the main sequence ($M_1=\Mone\,\msun$), the companion has $M_2=\MtwoA\,{\rm (stat)}^{+\sysBiasUp}_{-\sysMoneDown}\,{\rm (sys)}\,\msun$, with a statistical $3\sigma$ lower limit of \MtwoAthreelo\,$\msun$. The $3\sigma$ bounds on the orbit and the host imply floors, checked with a proof assistant, of $M_2\geq\certIso\,\msun$ for the isochrone host and $\geq\certGrav\,\msun$ for any host that the measured gravity allows, which excludes a single neutron star. The floor for a host of any mass, \certAny\,$\msun$, falls to \fMthreeloStack\,$\msun$ for pessimistic parallax errors, so it does not.
Seven lines in the 12 public HERMES spectra give the same radial-velocity (RV) amplitude. A second code gives $K=\rviK\pm\rviKjk\,\kms$, against the $\rviKpred\pm\rviKpredErr\,\kms$ predicted for a dark companion.
No single star or pair fits within the system's light, and three stars need a host \dexThree\,dex below the measured gravity. Light and gravity do allow a compact hierarchy of \famNlo\ to \famNhi\ F, G or K dwarfs around a host of \famHostLo--\famHostHi\,$\msun$. A search of the spectra for its lines excludes those carrying $\geq\famGbeta\%$ of the light, which injection tests recover at $\geq\hierGmin$ times the null scatter, but not seven or eight K or G dwarfs of \famSmLo--\famSmHi\,$\msun$ carrying \famSbetaLo--\famSbetaHi\%.
The orbit agrees with the DR2 and DR3 astrometry, but the period rests on \gaia\ alone, the parallax significance is below the DR3 threshold, and two archival RVs neither confirm nor contradict the orbit. A heuristic class score with stated priors gives $P({\rm BH})=\PBHk$--\PBHlaneOurs, \PBHkSceptic--\PBHsceptic\ for a sceptical prior and \PBHcombK\ with every sceptical choice at once. Full-orbit RVs through the next two periastra, ultraviolet photometry and \gaia\ DR5 are the decisive tests.
\end{abstract}


\begin{figure}[b!]
\centering\includegraphics[width=0.41\textwidth]{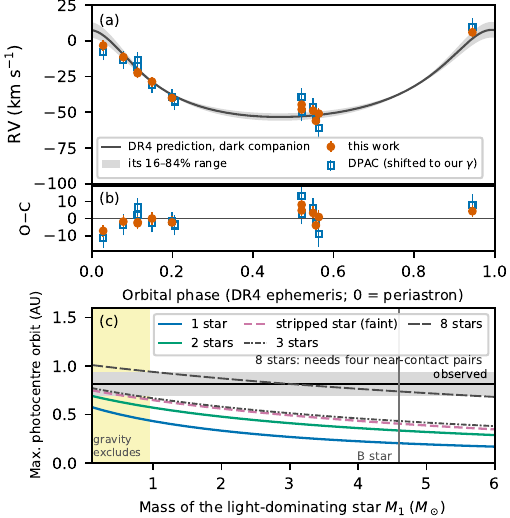}
\caption{(a) HERMES RVs (ours; DPAC's shifted to our $\gamma$) folded on the DR4 ephemeris, against the curve the DR4 orbit predicts for a dark companion (only $\gamma$ fitted). (b) Residuals, with total errors. The RVs follow the prediction for the DR4 period and shape; (c) tests the companion's light: the largest photocentre orbit that one, two, three or eight equal MS stars, or a faint stripped star, can make within the system's light, against the host mass and the observed $a_0/\varpi$ (band: simultaneous $3\sigma$-low value and its mirror). The gravity excludes the yellow region; the vertical line is the B star's isochrone mass.}
\label{fig:rv}
\end{figure}

\section{Introduction}\label{sec:intro}
\gaia\ astrometry \citep{GaiaMission2016} finds dormant black holes (BHs) through the orbit they impose on a luminous companion \citep{ElBadry2023a,ElBadry2023b,GaiaBH3}.
The fourth data release (DR4) publishes 126 BH-candidate rows in \texttt{gaiadr4.bh\_two\_body\_orbit}: 26 `solid', 29 `uncertain' and 71 `refuted or unreliable' \citep{GaiaDR4BH2026}.
Rows are `uncertain' for several reasons, for example a missing luminous-star mass, or a minimum companion mass below twice the luminous mass. In the latter case an evolved or stripped luminous star with a main-sequence (MS) companion cannot be excluded \citep[][Sect.~2]{GaiaDR4BH2026}.
That caution is well founded. Claimed dormant BHs around B and evolved stars have repeatedly turned out to be stripped stars with luminous, rapidly rotating gainers \citep{Liu2019,Shenar2020,Rivinius2020,Bodensteiner2020,Frost2022,ElBadryQuataert2021,Jayasinghe2021,Jayasinghe2022}.
Genuine dormant BHs with massive companions are rare but real \citep{Shenar2022}, and searches of massive single-lined binaries have found further candidates \citep{Mahy2022}.

\bhoi\ (\gaia\ DR4 2232326539342829056) is a B star with a purely astrometric orbit.
DPAC gives $M_1=\ADPACmone\,\msun$, with an upper bound of \MoneDPACup, and $M_2=\MtwoDPACcat$ (\MtwoDPAClo--\MtwoDPAChi)\,$\msun$. The lower bound of this mass range misses twice $M_1$ (\twoMone\,$\msun$), consistent with DPAC's stated criterion for `uncertain' rather than `solid'. With our higher $M_1$ the ratio is lower still, $M_2/M_1\approx\ratioOurs$, so by that criterion the source stays `uncertain'. We replace the criterion by an explicit calculation of the light and photocentre of every luminous configuration.

DPAC obtained 14 HERMES RVs (from He\,{\sc i} 4471; their Table D.1) and plotted them against the astrometric prediction in their follow-up figure for non-solid sources.
\citet{Qi2026} used the 14 RVs to choose the astrometric node and the systemic velocity. They overlaid the RVs on the dark-companion RV curve and found a residual rms of 6.6\,$\kms$. They also added a LAMOST spectrum, of class B6 with H$\alpha$ in absorption, and found its RV consistent.
\citet{An2026}, who re-assessed all 29 uncertain rows, list it as `unverified'. All 39 RVS epochs are flagged invalid, and their one external RV, from an SDSS-V spectrum, is $-27.2\pm6.6\,\kms$.
The source is not among the 23 OB+BH candidates of \citet{Janssens2026} or the hot-star candidates of \citet{Liu2026}, and SIMBAD lists no publication on it.

The candidate and the spectra are therefore DPAC's.
We measure the RV amplitude from the public spectra with a different method and a free amplitude, and line by line in \nLines\ lines, five of them He\,{\sc i} lines that DPAC did not use. We derive mass floors that need no evolutionary model, although the gravity floor still uses a model atmosphere and a bolometric correction. We derive the parallax-free mass and the stellar parameters, test every luminous configuration against the photocentre orbit, vet the raw epoch astrometry, and add TESS and multi-wavelength limits. We also search the spectra for a second line system, with injection tests (Sect.~\ref{sec:ss}). Finally, we compare the orbit with the DR2 and DR3 astrometry and have the arithmetic of the mass floors checked by a proof assistant.

\section{Data}\label{sec:data}
\paragraph{Gaia DR4} The \texttt{Orbital} solution has significance \signif\ and goodness of fit \gof. Table~\ref{tab:sys} lists all its elements and the RV sign convention.
We correct the parallax for the DR4 \texttt{tentative\_parallax\_bias} ($\plxbias$\,mas) and add a 15-$\mu$as zero-point systematic, with variants of 7 and 30\,$\mu$as and of no correction.
Masses use the documented $12\times12$ correlation order of the solution \citep{Arenou2026}. The epoch astrometry, epoch photometry and source parameters come from the Flatiron Bhumi per-source DR4 files and the ESA archive.

\paragraph{HERMES spectra} Twelve of DPAC's 14 exposures are public in the Mercator HERMES archive \citep{HermesArchive2026}, but the two of the night of 2026 Aug 23/24 are not. The data have $R\approx85\,000$ over 377--900\,nm \citep{Raskin2011} and signal-to-noise 19--60.
The archive's merged spectra are already barycentric: between epochs the telluric O$_2$ and H$_2$O bands shift by the change in barycentric correction, while interstellar Na\,{\sc i} and K\,{\sc i} stay fixed. We use the spectra in that frame.
The epochs span \rvSpanD\,d, or \rvSpanCyc\ of a cycle, and sample two orbital-phase intervals, 0.52--0.56 and 0.95--0.20 (Table~\ref{tab:rv}). The amplitude therefore rests on the DR4 orbit shape, and the RVs do not test the period (Sect.~\ref{sec:rv}).

\paragraph{Other data} TESS \citep{Ricker2015} observed the star in \tessSectors\ sectors, and we use the QLP light curves \citep{Huang2020QLP}.
No GALEX, Swift/UVOT or XMM-OM data cover the position. X-ray limits come from the ROSAT All-Sky Survey \citep{Boller2016}, and DR4 PSF-residual images give a high-contrast imaging limit.

\begin{deluxetable*}{lclc}
\tablecaption{\bhoi: DR4 orbit and derived quantities\label{tab:sys}}
\tablehead{\colhead{Quantity} & \colhead{Value} & \colhead{Quantity} & \colhead{Value}}
\startdata
$P$ (d) & $\Porb\pm\Porberr$ & $T_{\rm eff}$ (K; adopted) & $15\,500\pm1000$ \\
$e$ & $\ecc\pm\eccerr$ & $\log g$ (cgs; adopted error) & $\loggspec\pm0.20$ \\
$i$ (deg) & $\inc\pm\incerr$ & $v\sin i$ ($\kms$) & $\vsini\pm\vsiniSys$ \\
$\omega$ (deg; DR4, photocentre) & $\omegaDR\pm\omegaDRerr$ & $M_1$, isochrones ($\msun$) & $\Mone$ \\
$\Omega$ (deg; DR4) & $\OmegaDR\pm\OmegaDRerr$ & $M_1$, $\log g$ + radius ($\msun$) & $\Mspec$ \\
$T_p$ (d after J2017.5) & $\TpDR\pm\TpDRerr$ & $K$, five non-DPAC He\,{\sc i} lines ($\kms$) & $\KnonDPACoj$ \\
$T_p$ (MJD) & $\TpMJD\pm\TpDRerr$ & $K$, our CCF / DPAC RVs ($\kms$) & $\Kours$ / $\Kdpac$ \\
$a_0$ (mas) & $\azero\pm\azeroerr$ & $K_{\rm pred}$, dark companion ($\kms$) & $\KpredErr$ \\
$\varpi$ (mas; catalogue / corrected) & \plxcat\ / \plxcorr & $\kappa=K_{\rm pred}/K$, ours / DPAC & $\kappaOurs$ / $\kappaDpac$ \\
$f_{M}=(a_0/\varpi)^3/P^2$ ($\msun$) & \fMastro\ ($3\sigma>\fMthreelo$) & $\gamma$ ($\kms$) & $\gammaRV\pm\gammaRVerr$ \\
$M_{G,0}$ (mag) & $\MGzero\pm\MGzeroerr$ & $M_2$, astrometry + our RVs ($\msun$) & $\MtwoRV$ \\
$M_2$, astrometry ($\msun$; stat.) & $\MtwoA$ ($3\sigma$ low: \MtwoAthreelo) & $M_2$, parallax-free $K$+$i$ ($\msun$) & $\Mtwodyn$ \\
$M_2$, gravity-conditioned floor ($\msun$) & $\geq\certGravTwo$ & $d$ (pc; from the corrected $\varpi$) & \dist \\
$M_2$, proved corner floor, isochrone host ($\msun$) & $\geq\certIso$ & $K$, second code ($\kms$) & $\rviK\pm\rviKjk$ \\
\enddata
\tablecomments{RV sign convention: with $K>0$ the RVs use $\omega+180^\circ=\omegaRV^\circ$ (and $\Omega+180^\circ=\OmegaRV^\circ$), the branch that the RVs select by $\Delta\chi^2=\branchDchi$ (median over orbit draws) (Sect.~\ref{sec:rv}); $T_p$ is unchanged. J2017.5 = JD 2457936.875. The $K$ values with the orbit marginalised are importance-sampled posteriors (Sect.~\ref{sec:rv}). The two floors are corner bounds proved in Sect.~\ref{sec:astro}; the second-code $K$ is at the DR4 elements, with a jackknife error. Systematics of $M_2$ are in Sect.~\ref{sec:mass}; the isochrone $M_1$ error is limited by the 0.2-$\msun$ grid and excludes rotation and metallicity systematics; the fitted (LTE) $\log g$ error is $\pm\loggFitTot$, and we adopt 0.20 and test 0.30 (Sect.~\ref{sec:lum}).}
\end{deluxetable*}

\section{Analysis}\label{sec:analysis}
\subsection{The astrometric orbit}\label{sec:astro}
We refitted the raw DR4 transits with our vetting code. It fits a single Keplerian with the 2018 refocus step, screens outliers, builds a period profile, tests scan-angle harmonic models and computes a profile-likelihood mass bound.
The refit reproduces the orbit, with $P=\vetRefitP$\,d, $e=\vetRefitE$, $a_0=\vetRefitAzero$\,mas and $i=\iRefit^\circ$, all within $1\sigma$ of the catalogue. The refit has $\chi^2/{\rm dof}=\vetErrScale$, an error inflation of \errInflation.
The DR4 solution fits an astrometric jitter term (\astroJitter\,mas) and has \texttt{tuwe} $=\tuweDR$, so its covariance probably already absorbs the excess scatter that our jitter-free refit shows. If it does not, scaling the covariance accordingly gives $M_2=\MtwoAInfl\,\msun$ with a $3\sigma$ floor of \MtwoAthreeloInfl\,$\msun$.

No other period competes: the next minimum of the period profile is worse by $\Delta\chi^2=\vetAliasDchi$.
A pure scan-angle (`K35') model is worse than the orbit by $\Delta{\rm BIC}=\vetKdBIC$, and adding it to the orbit changes the BIC by only $\kBICadd$.
The refocus step has no effect, no transit is an outlier, and no source lies within 6\arcsec.

Two checks warn. The first is the parallax significance, $\varpi/\sigma_\varpi=\plxSig$. The DR3 non-single-star pipeline kept an orbit only if $\varpi/\sigma_\varpi>20\,000/P$, with $P$ in days \citep{Halbwachs2023}. That threshold is \plxSigNeeded\ here. This solution misses it by a factor of \halbFactor\ and would pass only for $P\geq\halbPneed$\,d. DR4 replaced the cut by $\varpi/\sigma_\varpi>\max(7,\,700/P^{2/3})$ \citep{Arenou2026}, which is \plxSigDRfour\ here and is passed. The DR3 cut is a population filter against spurious short-period orbits. It says that orbits like this one are more often wrong, but it does not test this one, which the other checks of this section do.

The second warning is the photometry-versus-scan-angle test, flagged because the source is variable and has no astrometric matched transits in the DR4 variability table. Its permutation test shows no blend signal ($p=\photScanP$). In DR3 the source had RUWE \vetRuweDRthree\ and no non-single-star solution. The DR3 cut would have removed this orbit, but we cannot verify that this is why none was published.

\paragraph{Earlier releases and time slices} A real orbit must have biased the single-star solutions of DR2 and DR3 in a predictable way. We took the star's DR4 transits inside the DR2 and DR3 time windows and fitted a five-parameter model to the orbit's along-scan signal for 4000 draws from the DR4 covariance. We then compared the resulting proper-motion and parallax offsets from DR4 with the catalogue ones.

The comparison uses mean release-to-release offsets and error scalings that we calibrated on bright field stars. All six offsets agree within \rhMaxZ$\sigma$. From the errors alone, $\chi^2=\rhChiOrb$ for \rhDof\ values, against \rhChiNo\ for no orbit. With the covariance of our calibrated analysis the values are \rhChiOrbCov\ against \rhChiNoCov. The predicted DR3 excess noise, \rhEpsPred\,mas (\rhEpsLo--\rhEpsHi), matches the catalogued \rhEpsObs\,mas. The offsets are only 0.1--0.2\,mas\,yr$^{-1}$, so this is a consistency test, not a second measurement of $a_0$. The calibration is not part of the code archive, which holds only the six offsets and their errors, and the difference between DR3 and DR2 alone does not prefer the orbit.

The parallax needs a separate note. The single-star fits of DR2 and DR3 gave $\plxDRtwo\pm\plxDRtwoErr$ and $\plxDRthree\pm\plxDRthreeErr$\,mas, below the DR4 orbital solution. That solution has \plxcat\,mas in the catalogue and \plxcorr\,mas after the bias correction, which DPAC calls tentative. In the comparison above, DR3 is \rhPlxObs\,mas below DR4 after the mean offset between the releases, and the orbit accounts for \rhPlxPred\,mas of that. The remainder, $\rhPlxZ\sigma$, is the largest of the six residuals. For LB-1, simulations show that leaving the orbit out of the fit lowers the parallax by a median of 0.05\,mas \citep{WenLB2026}. The direction matters, because a smaller parallax means a larger orbit and a heavier companion. The companion has \MtwoPlxDRthree\,$\msun$ with the DR3 parallax and \MtwoAnobias\,$\msun$ with the uncorrected DR4 one, and the corrected DR4 parallax that we adopt gives the lowest mass of these choices.

In the DR4 epoch astrometry itself the catalogue orbit, with its shape fixed, is recovered at full size in every time slice. This test uses \otsN\ of \otsNall\ transits. The other 14 lack an observation or a quantity that the fit needs, and none is flagged as blended. The amplitude of the orbit is $\otsDRtwo\pm\otsDRtwoErr$ of the catalogue $a_0$ in the DR2 window, $\otsDRthree\pm\otsDRthreeErr$ in the DR3 window and $\otsAfter\pm\otsAfterErr$ after it. The signal is therefore not confined to the late data. The early slices are the DR2 and DR3 observations reprocessed, so they test stability in time, not a second instrument.

The astrometric mass function $f_M$ does not depend on the inclination or on $M_1$. On the normal photocentre branch, $\beta<M_2/(M_1+M_2)$, where the photocentre lies on the host's side of the centre of mass, $f_M$ bounds the companion's mass from below whatever its light (a luminous companion needs more). The reversed branch is discussed in Sect.~\ref{sec:rv}. The bound is $M_2>\fMthreelo\,\msun$ at $3\sigma$ even for $M_1\to0$, above the maximum mass of a neutron star, $\approx$2.2--2.3\,$\msun$ \citep[e.g.][]{Rezzolla2018}. With a 30-$\mu$as zero-point error or with inflated errors this floor falls near that maximum, to \fMthreeloZp\ and \fMthreeloInfl\,$\msun$, and with both it falls below, to \fMthreeloStack\,$\msun$. The any-host floor alone therefore does not exclude a neutron star, and that exclusion rests on the gravity-conditioned floor.

Combined with the $3\sigma$ gravity floor on the host ($M_1\geq\MspecThreeLoBB\,\msun$; Sect.~\ref{sec:bstar}), the $f_M$ floor gives $M_2\geq\certGravTwo\,\msun$ with no isochrone and no light budget, if the companion is dark. The floor is \MtwoGravZp\,$\msun$ with 30\,$\mu$as, and \MtwoGravS\ and \MtwoGravSZp\,$\msun$ for a 0.30-dex gravity error. The host radius in this floor comes from the system's $M_{G,0}$, a bolometric correction and $T_{\rm eff}$ (Sect.~\ref{sec:bstar}). A companion that supplies a share $\beta$ of the light lowers the host's gravity floor by a factor $1-\beta$. The same companion also shrinks the photocentre orbit, $a_0=a\,[q/(1+q)-\beta]$, and this effect dominates. The floor rises to \vaFloorA, \vaFloorB\ and \vaFloorC\,$\msun$ for $\beta=0.005$, 0.05 and 0.10, and the quoted floor is the minimum, at $\beta=0$.

These floors are corner bounds, which take $f_M$ and $M_1$ at their $3\sigma$-low values together. We had the arithmetic checked with the Lean proof assistant and the library of \citet{Mathur2026cert}. The inputs are rounded to the conservative side. Given $f_M\geq\fMthreelo\,\msun$, Lean proves $M_2\geq\certAny\,\msun$ for any host of at least 0.01\,$\msun$. It proves $M_2\geq\certGrav\,\msun$ for $M_1\geq\certGravM\,\msun$, the gravity bound of \MspecThreeLoBB\,$\msun$ rounded down. It also proves $M_2\geq\certIso\,\msun$ for $M_1\geq\MoneThreeLo\,\msun$, the $3\sigma$-low isochrone mass. In each case it also proves that the next 0.01\,$\msun$ does not follow. Versions 1 and 2 of this paper gave the gravity floor as $>4.0\,\msun$, a rounded Monte Carlo value, and the proved bound is \certGrav\,$\msun$. The proofs are conditional and assume a dark companion on a Keplerian orbit and the stated bounds on $f_M$ and $M_1$. They check the step from those inputs to the floor, not the inputs.

\subsection{Radial velocities}\label{sec:rv}
We measured RVs by cross-correlation against a leave-one-out template. For each spectrum the template is the mean of the other 11 spectra, each shifted to the rest frame by its current velocity estimate.
The windows are He\,{\sc i} 4026, 4144, 4388, 4922, 5876 ($\pm11$\,\AA, excluding Na\,D) and 6678, He\,{\sc i} 4471 with Mg\,{\sc ii} 4481, and Si\,{\sc ii} 4128/31. Each spectrum is correlated over a fixed set of pixels, and the peak is a parabola fitted within $\pm30\,\kms$ of the maximum.
Started from zero velocities, the iteration converges in \ccfIter\ steps, to within \slStart\,$\kms$ of the result started from He\,{\sc i} 4471 centroids.

A regression test perturbs the input velocities by 8\,$\kms$ rms. The output moves with slope \slSlope, where the leave-one-out expectation is $-1/11$. A template that contains the spectrum itself instead returns the input, with slope \slVfiveSlope\ and correlation \slVfiveCorr. Scaling the orbital signal in the spectra by 0, 0.5 and 1.5 and re-measuring returns $K$ in proportion (slope \scaleSlope) and the same residuals (\scaleRms\,$\kms$), consistent with a single fixed point. The run with the signal removed stops at the 40-step cap, at $K\approx0$. Instead, the residual scatter is shown to be in the data by its correlation between lines (below) and by DPAC's separate reduction.

We set the zero point on the narrow Si\,{\sc ii} and Mg\,{\sc ii} lines of the template, which agree to $\zpMetalSd\,\kms$, whereas the He\,{\sc i} 4471 centroid is pulled by its forbidden component.
The per-window velocities scatter by \sigPool\,$\kms$ (robust, at the median signal-to-noise). Scaled by signal-to-noise and divided by $\sqrt{8}$, this scatter gives the formal per-epoch errors of \errMin--\errMax\,$\kms$ (Table~\ref{tab:rv}).

All rms values are residual standard deviations, with $n-2$ degrees of freedom where $\gamma$ and $K$ are fitted, and with $n-1$ about the dark-companion curve, where only $\gamma$ is fitted. The rms about the dark-companion RV curve is \rmsOurs\,$\kms$ (DPAC's values: \rmsDpac\,$\kms$), so we add a jitter term of \jitOurs\,$\kms$ in quadrature. The jitter is set to its maximum-likelihood value in the fit with free $K$ at the DR4 elements and held fixed over the orbit draws.

We also marginalised the jitter instead, with a log-uniform prior over 0.1--30\,$\kms$, which gives a posterior median of \vaJitMarg\,$\kms$. Marginalising leaves $K$, $\kappa$ and the $\kappa$ limit below unchanged ($\kappa>\vaKapMarg$), and moves the $3\sigma$ floor of the parallax-free mass from \Mtwodynthreelo\ to \vaDynMarg\,$\msun$. Resampling the epochs, with the two same-night pairs kept together, is more conservative. It widens the 16--84\% range of $K$ to \vaKbootLo--\vaKbootHi\,$\kms$, and it lowers the $\kappa$ limit to \vaKapBoot\ and the parallax-free floor to \vaDynBoot\,$\msun$.

The two same-night pairs, \pairOneMin\ and \pairTwoMin\,min apart, differ by $\pairOneDiff\pm\pairOneErr$ and $+\pairTwoDiff\pm\pairTwoErr\,\kms$, consistent with their formal errors. In He\,{\sc i} 4471 and Mg\,{\sc ii} 4481 alone the first pair differs by $\pairOneHeFour$ and $\pairOneMgTwo\,\kms$. These differences match DPAC's \sameNightDpac-$\kms$ difference for the same pair, measured from He\,{\sc i} 4471, and show the single-line noise at signal-to-noise $\approx25$.
Our RVs differ from DPAC's by $\rvDiffMean\pm\rvDiffSd\,\kms$ (mean and sample standard deviation). The two sets come from the same spectra with different methods, and DPAC used He\,{\sc i} 4471 alone.

\paragraph{Line by line} Independently of the cross-correlation, we fitted single Gaussians at each epoch to every He\,{\sc i} line in our cross-correlation windows that is strong enough for a single-line fit, and to Mg\,{\sc ii} 4481. For each line we fitted $\gamma$ and $K$ at the DR4 elements (Table~\ref{tab:lines}).
All \nLines\ lines give the same amplitude, consistent with a common $K$, with values from \KlineMin\ to \KlineMax\,$\kms$ and $\chi^2=\lineChi$ for \lineDof\ degrees of freedom. This diagonal $\chi^2$ is descriptive, because the lines share epochs and their residuals are correlated (Sect.~\ref{sec:rv}). No second spectrum is seen in any of the lines, down to the injection limits of Sect.~\ref{sec:lum}. The weakest, He\,{\sc i} 4388, gives the lowest value.

The five He\,{\sc i} lines that DPAC did not use give $K=\KnonDPAC\pm\KnonDPACerr\,\kms$ at the DR4 elements. With the orbit uncertainties marginalised they give $\KnonDPACoj\,\kms$ and $\kappa=\kappaNonDPAC$. These errors come from the residual scatter. A delete-one jackknife over the epochs accounts for the leverage of the single epoch near RV maximum. The jackknife gives $\pm\KnonDPACjk\,\kms$ for the line mean, with a range of \KnonDPACjkLo--\KnonDPACjkHi, and $\pm\KccfJk\,\kms$ for the cross-correlation RVs. The leverage point, at phase 0.945, is the only epoch near RV maximum, and without it the cross-correlation $K$ falls to \KccfJkLo\,$\kms$. The jackknife errors do not change $\kappa$, whose error is dominated by $K_{\rm pred}$.

The residuals are correlated between lines, with a mean pairwise correlation of \corrLines\ over all seven lines and \corrFive\ over the five He\,{\sc i} lines. Averaging the five He\,{\sc i} lines lowers the rms from \rmsSingleLine\ to \rmsMeanLines\,$\kms$, not to the \rmsIndepExpect\,$\kms$ expected for independent errors. About \sigCommon\,$\kms$ of the scatter is therefore common to all lines. This common scatter may be pulsation or a small mismatch of the orbital elements. Slowly pulsating B stars show RV variations of a few $\kms$ \citep{DeCatAerts2002}, and the RVs prefer a periastron \bestOffDays\,d from the DR4 value. Twelve epochs cannot separate the two.

\begin{deluxetable}{lcc}
\tablecaption{RV semi-amplitude line by line\label{tab:lines}}
\tablehead{\colhead{Line} & \colhead{$K$ ($\kms$)} & \colhead{rms ($\kms$)}}
\startdata
He\,{\sc i} 4026 & $\KlineA\pm\KlineAerr$ & \KlineArms \\
He\,{\sc i} 4922 & $\KlineB\pm\KlineBerr$ & \KlineBrms \\
He\,{\sc i} 5876 & $\KlineC\pm\KlineCerr$ & \KlineCrms \\
He\,{\sc i} 6678 & $\KlineD\pm\KlineDerr$ & \KlineDrms \\
He\,{\sc i} 4388 & $\KlineG\pm\KlineGerr$ & \KlineGrms \\
mean of the five He\,{\sc i} above & $\KnonDPAC\pm\KnonDPACerr$ & \KnonDPACrms \\
He\,{\sc i} 4471 (DPAC's line) & $\KlineE\pm\KlineEerr$ & \KlineErms \\
Mg\,{\sc ii} 4481 & $\KlineF\pm\KlineFerr$ & \KlineFrms \\
mean of all seven & $\KsixLines\pm\KsixLineserr$ & \nodata \\
cross-correlation (eight windows) & $\KccfDR\pm\KccfDRerr$ & \KccfDRrms \\
\enddata
\tablecomments{Single-Gaussian centroids per epoch; $\gamma$ and $K$ fitted at the DR4 $P$, $e$, $\omega$ and $T_p$; errors from the residual scatter (a jackknife gives $\pm\KnonDPACjk$ for the five-line mean and $\pm\KccfJk$ for the cross-correlation). These errors exclude the orbit uncertainties, which the marginalised values in the text and Table~\ref{tab:sys} include. The systemic velocities of single-Gaussian fits differ between lines by up to \gammaSpread\,$\kms$, as expected for blended He\,{\sc i} profiles; $K$ is unaffected.}
\end{deluxetable}

\paragraph{Amplitude and phase} We importance-sampled the DR4 orbit with each RV set, using $\nDraws$ draws from its $12\times12$ covariance. The draws use the bias-corrected parallax plus a 15-$\mu$as zero-point scatter, with $e$ clipped to 0--0.95. For our RVs the effective sample sizes are $\approx\essFree\,000$ with a free $K$ and $\approx\essDark\,000$ for a dark companion. Each RV set has a Gaussian likelihood with variance $\sigma_{\rm f}^2+s^2$ per epoch and no correlations between epochs. For a dark companion $K=K_{\rm pred}$ and $\gamma$ is solved analytically, with the better of the two node signs. With a free amplitude, $\gamma$ and $K$ are marginalised analytically with flat priors and $K$ is then drawn from its Gaussian conditional. The quoted values are weighted quantiles.

With a free amplitude, our cross-correlation RVs give $K=\Kours\,\kms$ and DPAC's give $\Kdpac\,\kms$. The centre of our value lies 1.1\,$\kms$ above the DR4-element fit (Table~\ref{tab:lines}) because the RV-weighted orbit draws favour a periastron a few days early, where the fitted $K$ is larger.
The DR4 orbit predicts $K_{\rm pred}=\KpredErr\,\kms$ for a dark companion, with a \KpredPct\% uncertainty dominated by the inclination.
The ratio $\kappa=K_{\rm pred}/K$ is $\kappaOurs$ for our RVs and $\kappaDpac$ for DPAC's. A dark companion predicts $\kappa=1$, and a luminous one $\kappa=|1-\beta(1+q)/q|$, where $\beta$ is its $G$-band light fraction and $q=M_2/M_1$.

These RVs test one combination, $(a_0/\varpi)\sin i/\kappa$, and they do not separately confirm the inclination.
Nor do they measure the period. A Keplerian fitted to the 12 RVs alone, with all six elements free, prefers $P\approx\rvoPbest$\,d, with $\chi^2=\rvoChi$ for \rvoDof\ degrees of freedom. At $3\sigma$ this fit allows two ranges, \rvoPlo--\rvoPloHi\,d and every period from \rvoPgap\,d up to the longest we can test. The RVs alone prefer \rvoPbest\,d to the DR4 period by $\Delta\chi^2=\rvoDchiDR$, and a circular orbit of \rvoPcirc\,d fits nearly as well as the best fit ($\Delta\chi^2=\rvoDchiCirc$). The period is from \gaia\ alone.

The RVs also fix the periastron time. With $K_{\rm pred}$, $e$ and $\omega$ fixed by the astrometry, the best-fitting periastron lies \bestOffDays\,d ($\phaseSig\sigma$) from the DR4 $T_p$ ($\pm\TpErrRV$\,d when propagated to the epochs of the RVs with the $P$--$T_p$ correlation). Only \phaseFrac\% of random periastron offsets fit our RVs as well as the DR4 $T_p$ (\phaseFracDpac\% for DPAC's). This measures how precisely the RVs locate periastron, to a few days, and is not a false-alarm probability.

For a companion that adds nothing to the lines we measure, such as one cooler than about B9, whose He\,{\sc i} lines vanish, or a hot stripped star, the 97.5\% one-sided lower limit $\kappa>\kappaTwoFive$ (\kappaTwoFiveLines\ from the He\,{\sc i} lines) gives $\beta(1+q)/q<\lightLimit$--\lightLimitLines. With $q\geq1$ such a companion carries less than \lightLimitHalf--\lightLimitLines\ of the light. This holds on the normal branch, $\beta<q/(1+q)$, where the photocentre lies on the host's side of the centre of mass. The RVs cannot select the branch, because the two node signs map onto each other.

The reversed branch fails on other grounds. If the B star supplies at least half of the light there, $|a_0|<a/2$, which reaches the $3\sigma$-low $a_0/\varpi$ only for $M_1\geq\vaRevMone\,\msun$, about four times the isochrone mass. If instead a companion without lines supplied more than half of the light, every line would be at most half as deep as in the model of the B star. Mg\,{\sc ii} 4481, however, matches the model, with a depth scale of \mgScale\ (Fig.~\ref{fig:spec}). Mg\,{\sc ii} 4481, which A-type stars also show, gives the same $K$ ($\KlineF\pm\KlineFerr\,\kms$). A companion with B-type He\,{\sc i} lines would dilute $K$ roughly as it dilutes the photocentre and leave $\kappa\approx1$. This assumes that its share of the measured lines equals its share of the $G$-band light, which we have not calibrated with injected companion spectra. For such companions this test is blind, and only the light budget (Sect.~\ref{sec:lum}) applies.

For the DR4 period and shape, these RVs show a signal with the phase and scale that the orbit predicts. They also select the node branch, whose other sign is worse by $\Delta\chi^2=\branchDchi$, the median over orbit draws. An amplitude that matches the prediction tests the orbit, not the darkness of the companion. Among the other `uncertain' DR4 rows, \citet{An2026} find $K/K_{\rm pred}=0.97\pm0.10$ for Gaia-BHOI-098, which is LSS\,1922, a hydrogen-deficient supergiant. Here, too, the amplitude does not exclude a faint compact multiple of F/G dwarfs, class F of Sect.~\ref{sec:disc}. Such a multiple carries $\approx$7.5\% of the light and predicts $\kappa\approx\kappaFhi$--\kappaFlo, within $1\sigma$ of the measurement. The $\kappa$ likelihood favours a dark companion over it only by $\approx$\kappaLRFlo--\kappaLRFhi:1. A direct search for its lines is needed (Sect.~\ref{sec:ss}).
Combining $K$ with the DR4 inclination gives a primary mass function free of $a_0$ and the parallax. The combination yields $M_2=\Mtwodyn\,\msun$ ($3\sigma>\Mtwodynthreelo$), consistent with the astrometric value.

\paragraph{A second code} To test the method we measured the RVs again with separately written code. It sets the continuum of each window with an iterative upper-envelope polynomial and finds each velocity from the $\chi^2$ of a shifted, scaled leave-one-out median template on a velocity grid, in the same eight windows. After a constant offset the two sets agree to \rviSd\,$\kms$ rms. At the DR4 elements the second set gives $K=\rviK\,\kms$, with a formal error of \rviKform\ and a jackknife error of \rviKjk\,$\kms$. In mock data at the real epochs the formal error covers the true value only \rviCover\% of the time, so we quote the jackknife error. With the orbital elements drawn as independent Gaussians, $K=\rviKmarg\,\kms$, which is \rviZ$\sigma$ below $K_{\rm pred}$ ($\kappa=\rviKappa$). This measurement shares the spectra, the windows and the DR4 orbital shape with the first. It tests the code, not the data.

\begin{deluxetable}{ccccccc}
\tablecaption{HERMES RVs of \bhoi\ (barycentric)\label{tab:rv}}
\tablehead{\colhead{BJD$_{\rm TDB}-$2400000.5} & \colhead{Phase} & \colhead{RV} & \colhead{$\sigma_{\rm f}$} & \colhead{$\sigma_{\rm tot}$} & \colhead{S/N} & \colhead{DPAC}}
\startdata
\input{rvtable}

\enddata
\tablecomments{RV from the leave-one-out cross-correlation; formal error $\sigma_{\rm f}$ (window-to-window scatter scaled by S/N); total error including the fitted jitter $\sigma_{\rm tot}$; and the DPAC value for the same exposure \citep{GaiaDR4BH2026}, all in $\kms$. Phase from the DR4 periastron. Times are BJD(TDB), not the MJD(UTC) of DPAC's table.}
\end{deluxetable}

\subsection{The B star}\label{sec:bstar}
\begin{figure*}
\centering\includegraphics[width=\textwidth]{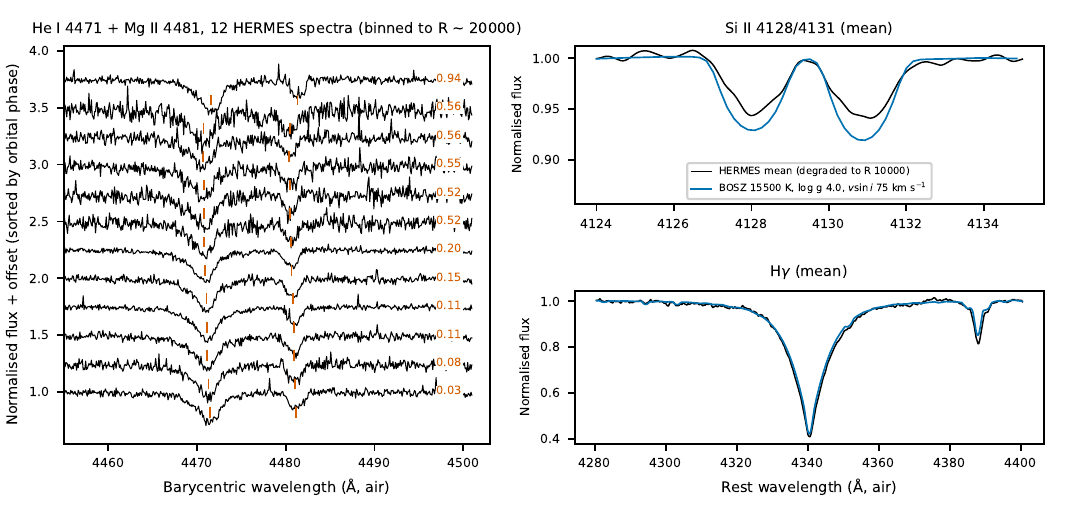}
\caption{Left: He\,{\sc i} 4471 and Mg\,{\sc ii} 4481 in the 12 HERMES spectra (archive barycentric frame, binned to $R\approx20\,000$), sorted by orbital phase (labels); ticks mark our cross-correlation RVs. One line set moves with the orbit.
Right: the rest-frame mean spectrum degraded to $R=10\,000$ (black) in the resolved Si\,{\sc ii} doublet and in H$\gamma$, against the BOSZ LTE model at 15\,500\,K and $\log g=4.0$, broadened to the adopted $v\sin i=\vsini\,\kms$ (blue; the grid fit's nearest node is 80\,$\kms$), also at $R=10\,000$. The model's Si\,{\sc ii} lines are deeper than observed (best-fit depth scale \siScale, against \mgScale\ for Mg\,{\sc ii} 4481). Light from a companion would weaken all lines alike, so we attribute the difference to temperature, silicon abundance or non-LTE effects. The He\,{\sc i} lines, conversely, are \heiExLo--\heiExHi\% stronger than the model (Sect.~\ref{sec:bstar}).}
\label{fig:spec}
\end{figure*}

The spectrum is that of a moderately rotating mid-B dwarf (Fig.~\ref{fig:spec}).
The Si\,{\sc ii} 4128/4131 doublet is resolved. Rotational-profile fits to it and to Mg\,{\sc ii} 4481 give $v\sin i=\vsini\pm\vsiniSys\,\kms$, and the individual fits range from \vsiniLo\ to \vsiniHi\,$\kms$.
The DR4 \texttt{vbroad} of $\vbroadGaia\pm\vbroadGaiaErr\,\kms$ is not a rotation measurement. That value comes from the hot-star pipeline with no contributing transits, and a star rotating that fast could not show the Si\,{\sc ii} doublet resolved. The rotation of this star is $\vsini\,\kms$, not \vbroadGaia.
For a spin aligned with the orbit, the equatorial velocity is $\approx\veq\,\kms$, \veqFracB\% of the critical $\vcrit\,\kms$, and the rotation period is $\approx\prot$\,d.
H$\alpha$ and H$\beta$ are in absorption at every epoch \citep[as in the LAMOST spectrum;][]{Qi2026}, so the star is not a Be star.

We compared the rest-frame mean spectrum, degraded to $R=10\,000$, with the BOSZ LTE grid \citep{Meszaros2024}, which stops at 16\,000\,K.
A fit of eight line windows prefers $T_{\rm eff}=\specTeff$\,K and $\log g=\specLogg$, on grid steps of 500\,K and 0.5\,dex.
For the gravity we fitted the H$\gamma$ and H$\delta$ wings with model fluxes interpolated between the grid's $\log g$ nodes. We normalised model and data over the same windows in the same way, with a linear continuum through the window ends, which makes the wing fit insensitive to the echelle blaze. This fit gives $\log g=\loggspec$ at 15\,500\,K, and \loggLo\ and \loggHi\ at 15\,000 and 16\,000\,K.
Changing the window width, the excluded core and the line used moves the gravity by \loggFitNorm\,dex rms, over a range of \loggNormLo--\loggNormHi. The temperature error adds \loggFitTeff\,dex, for a fitted (LTE) error of \loggFitTot\,dex.

We adopt $T_{\rm eff}=15\,500\pm1000$\,K, consistent with DR4 GSP-Phot (\gspPhotLo--\gspPhotHi\,K) and the LAMOST B6 class \citep{Qi2026}. We adopt $\log g=\loggspec\pm0.20$ to allow for non-LTE and model systematics, which we did not model. The LAMOST spectrum of 2023, which is not one of DPAC's (Sect.~\ref{sec:disc}), gives an independent check with the same models. Its H$\delta$, H$\gamma$ and H$\beta$ wings give $\log g=\lamLogg$ at 15\,500\,K, with a range of \lamLoggLo--\lamLoggHi\ over the same kind of fitting choices. At 15\,000 and 16\,000\,K they give \lamLoggCold\ and \lamLoggHot. The LAMOST gravity is not lower than the HERMES value.

Every significance below that uses the gravity is also given for 0.30\,dex. That variant also covers the extra systematic that a helium-rich stripped host would bring to solar-composition Balmer-wing gravities.

In equivalent width, the He\,{\sc i} lines are \heiExLo--\heiExHi\% stronger than the LTE model at 15\,500\,K and \heiExLoHot--\heiExHiHot\% stronger at 16\,000\,K. The ratio He\,{\sc i} 4471/Mg\,{\sc ii} 4481 is \heiMgObs\ against \heiMgMod\ in the model, while Mg\,{\sc ii} matches. We have not fitted the helium abundance, and three causes are possible. Non-LTE strengthening of He\,{\sc i} in mid-B stars would leave the Balmer-wing gravity as it is. A hotter star, which the grid edge and the shallow Si\,{\sc ii} lines (Fig.~\ref{fig:spec}) also allow, would raise $\log g$, $M_1$ and hence $M_2$. However, the lines would need about 17--18\,kK, beyond our adopted range. A helium-enriched surface, as in a stripped or post-mass-transfer star, would lower them. The LTE comparison cannot tell these apart, so the helium lines are an open item for a non-LTE analysis and not evidence that our masses are conservative.

With $M_{G,0}=\MGzero\pm\MGzeroerr$ we find $\log L/L_\odot=\logL$ and $R=\Rone\,R_\odot$. This magnitude uses $A_G=\AG\pm0.10$ from the Gaia catalogue. The colour excess gives \AGcolWC--\AGcolCCM\ with the hot-star coefficients of Sect.~\ref{sec:lum}. The SED fit there gives $A_G\approx\AGsed$, which would lower $M_1$ by \extdMone\ and $M_2$ by \extdMtwo\,$\msun$.
PARSEC isochrones \citep{Bressan2012} give $M_1=\Mone\,\msun$ on the main sequence, at logAge $\approx$\logAge\ and with a grid-limited error. This is above DPAC's $\ADPACmone\,\msun$, which comes from the NSS pipeline's estimate from the star's position in the HR diagram, whereas ours uses the spectroscopic temperature and gravity.

The gravity and radius give an isochrone-free $M_1=\Mspec\,\msun$, which exceeds \MspecThreeLoBB\,$\msun$ at $3\sigma$ (\MspecThreeLoS\,$\msun$ for a 0.30-dex error). The DR4 catalogue values agree: GSP-Phot gives $\log g=\gspLogg$ and FLAME gives $M=\flameM\,\msun$. However, they assume a single star on standard evolutionary tracks, so they are not an independent test of the gravity or of a stripped host. He\,{\sc ii} 4686 is absent, with a depth $<\heiiLim$\% at $3\sigma$. This is a conservative limit that adds the small measured offset of the line core to $3\sigma$.

TESS resolves the variability into g-mode frequencies of \tessFmin--\tessFmax\,d$^{-1}$, strongest at \tessTopP\,d with \tessTopAmp\,ppt, typical of slowly pulsating B (SPB) stars \citep{Pedersen2021}. Some of the strongest peaks are window sidelobes of one another, in two triplets split by 0.011\,d$^{-1}$. At least four independent frequencies remain, at 1.079, 1.306, 0.616 and 0.710\,d$^{-1}$. The SPB classification rests on this multi-frequency spectrum, not on the single strongest peak.

TESS pixels are 21\arcsec\ wide. The \gaia\ epoch photometry, with an rms of \gaiaPhotRms\,ppt against a median error of \gaiaPhotErr\,ppt, shows that the source varies, but it does not tie the TESS frequencies to it, and we made no pixel-level or centroid test. The SPB classification therefore assumes that the TESS signal comes from the target. The main-sequence host rests mainly on the gravity, temperature and luminosity, and the pulsations are support.
The \gaiaPhotP-d peak in the sparse \gaia\ photometry ($\gaiaAmpEight\pm\gaiaAmpEightErr$\,ppt, with errors from the scatter) is absent in TESS, which measures \tessAmpEightP\,ppt at that period. The peak is probably leakage of the g modes under \gaia's sampling. At the orbital period the \gaia\ amplitude is $\gaiaAmpOrb\pm\gaiaAmpOrbErr$\,ppt. There is no reflection or ellipsoidal signal, as expected at $i=\incShort^\circ$.

After removing the eight strongest frequencies, the highest-power box-shaped signal of a box search over 0.5--20\,d (\blsDepth\,ppt at \blsP\,d) lies in the g-mode band and is consistent with unremoved pulsation. The period grid is coarse for the 5-yr baseline and we made no injection tests, so this is not a calibrated limit on eclipses, and we do not use the absence of eclipses in the argument. At $i=\incShort^\circ$ the outer orbit cannot eclipse.
As a consistency note only, if the \tessTopPshort-d signal were rotation, it would imply $i_{\rm rot}\approx\irot^\circ$, close to the orbital inclination. The 8\% radius error alone makes this uncertain by $\pm\irotErr^\circ$, so it is not a measurement. The signal may instead be a g mode.

\subsection{Mass of the companion}\label{sec:mass}
For a dark companion the DR4 orbit alone gives $M_2=\MtwoA\,\msun$ (statistical) with the isochrone $M_1$, and $M_2>\MtwoAthreelo\,\msun$ at $3\sigma$.
For the systematic terms, DPAC's lower $M_1$ gives $-\sysMoneDown\,\msun$ ($M_2=\MtwoAdpacMone$), and not applying the parallax-bias correction gives $+\sysBiasUp\,\msun$ (\MtwoAnobias). A 30-$\mu$as zero-point error gives a $3\sigma$ floor of \MtwoAzpthirtylo\,$\msun$ (\MtwoComboThreeLo\,$\msun$ with DPAC's $M_1$ as well).
Conditioning the orbit on our RVs gives $\MtwoRV\,\msun$, and the parallax-free route gives $\Mtwodyn\,\msun$.

Every route places the companion above the maximum neutron-star mass, and so does the gravity-conditioned floor of \certGravTwo\,$\msun$, which needs no isochrone. That floor is a conservative corner, which takes the $3\sigma$-low values of $f_M$ and of $M_1$ together. It therefore holds with at least 99.7\% confidence ($\geq2.8\sigma$ one-sided) without using their independence, if the adopted gravity error and the DR4 astrometric errors are right. The adopted gravity error is 0.20\,dex, with an allowance for the non-LTE and model effects that we did not model. The 0.30-dex variant is a sensitivity test, not a calibration. A joint draw would place the 0.135\% point higher. The same holds for the isochrone host. The $3\sigma$ value of \MtwoAthreelo\,$\msun$ is a quantile of joint draws, and the proved corner bound is \certIso\,$\msun$ (Sect.~\ref{sec:astro}).

The astrometric mass function does not depend on the inclination, because $a_0$ is the full photocentre semi-major axis. Only the parallax-free route scales as $\sin^{-3}i$, and with our $K$ it gives $\MtwoKiDR\,\msun$ at the DR4 inclination.
For that route to fall below 5\,$\msun$ the inclination would have to be $\geq\iFive^\circ$, which is $\nsIFive\sigma$ above the DR4 value of $\inc\pm\incerr^\circ$, or $\geq\iFiveHi^\circ$ if $K$ is $3\sigma$ high.
The physical bound $\kappa\leq1$ caps the inclination at $\iMaxKappa^\circ$ even for a $3\sigma$-high $K$, and at $\iMaxKappaMed^\circ$ for the median $K$, within $0.5\sigma$ of the DR4 value.
In the DR4 covariance $a_0$ and $i$ are correlated ($\rho=\corrAI$), so a larger inclination would also raise $a_0$ by $\sim$\aShiftPct\% and with it the astrometric mass.

\subsection{Luminous alternatives}\label{sec:lum}
\begin{figure}
\centering\includegraphics[width=\columnwidth]{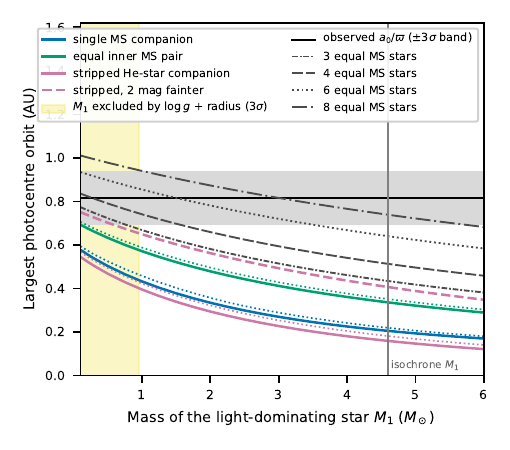}
\caption{Largest photocentre orbit that a luminous companion of any mass can produce, as a function of the mass $M_1$ of the light-dominating star.
Curves: a single MS companion, an equal-mass inner MS pair, a stripped helium star (solid: nominal system light $M_{G,0}=\MGzero$; coloured dotted: $2\sigma$ brighter), a stripped star 2\,mag fainter (dashed), and three (grey dash-dot), four (grey long-dashed), six (grey fine dots) and eight (grey dash-dot-long) equal MS stars. The thin vertical line marks the isochrone $M_1$.
The black line is the observed $a_0/\varpi$; the grey band runs from its simultaneous $3\sigma$-low value ($a_0$ low, $\varpi$ high) to the mirror value above. The yellow band marks host masses excluded at $3\sigma$ by the measured gravity and radius for the adopted 0.20-dex error (for 0.30\,dex the floor is \MspecThreeLoS\,$\msun$).}
\label{fig:lb}
\end{figure}

A luminous companion's light pulls the photocentre towards it: $a_0=a\,[M_2/(M_1+M_2)-\beta]$, with $a^3=(M_1+M_2)P^2$.
To make the same $a_0$, a luminous companion therefore needs more mass than a dark one, and more mass brings more light.
For host masses $M_1=0.1$--6\,$\msun$ we computed the largest photocentre orbit that any companion mass can make within the measured system light (Figs.~\ref{fig:rv}c and \ref{fig:lb}).
For MS companions, whether single stars, equal pairs or equal multiples of $N$ stars, we use PARSEC near-zero-age main-sequence magnitudes, the faintest of their mass. The table starts at \zamsMin\,$\msun$, which does not affect any threshold quoted here for $N\leq8$.

For a hot stripped helium star we use a hand-built mass--$M_G$ relation ($M_G=2.9-5.2\log M/\msun$) guided by \citet{Gotberg2018}. Because the bolometric corrections of 50--100\,kK helium stars are large and uncertain, we also show a variant 2\,mag fainter. The relation is not a calibrated input, so we quote the stripped-companion limits for the faint variant.

\paragraph{Single stars, pairs and stripped stars}
The gravity and radius exclude host masses below \MspecThreeLoBB\,$\msun$ at $3\sigma$ (\MspecThreeLoS\,$\msun$ for a 0.30-dex gravity error).
At the measured radius a host of 0.5, 1.0, 1.5 or 2.0\,$\msun$ would need $\log g=\loggNeedHalf$, \loggNeedOne, \loggNeedOneHalf\ or \loggNeedTwo. These gravities are \nsigHalf, \nsigOne, \nsigOneHalf\ and \nsigTwo$\sigma$ below the measurement, or \nsigHalfS, \nsigOneS, \nsigOneHalfS\ and \nsigTwoS$\sigma$ for 0.30\,dex.
The observed $a_0/\varpi$ is \aobsAU\,AU, and its $3\sigma$ low end is \aJointLo\,AU from a joint Monte Carlo of $a_0$ and $\varpi$, or \aobsAUlo\,AU if both are shifted by $3\sigma$ at once. We use the latter, more conservative value for the thresholds below.

No single MS companion or equal MS pair reaches the joint value at any host mass, even for a $2\sigma$ brighter system. Against the simultaneous value an equal pair comes within 1\% (\pairFloor\,AU) only around a 0.1-$\msun$ host. For $M_1\approx4\,\msun$ the limits are \alumSingleMoneFour\,AU (single) and \alumPairMoneFour\,AU (pair). Unequal pairs do no better. At every host mass we tested, 0.1--\Monemed\,$\msun$, the largest photocentre over all mass splits equals that of the equal pair, also with members below the \zamsMin-$\msun$ end of the isochrone table (added from the dwarf sequence of \citealt{PecautMamajek2013}).

Above the gravity floor, the largest photocentre from any single companion, pair or stripped star, including the faint variant, is \alumMaxGrav\,AU (\alumMaxGravBright\,AU for a $2\sigma$ brighter system). Above the lower floor for a 0.30-dex error it is \alumMaxGravS\,AU, which just reaches the $3\sigma$-low end.
A stripped host with a single MS gainer, the LB-1 and HR 6819 architecture, fails at every host mass: even at $M_1=0.1\,\msun$ it reaches only \singleGainer\,AU. A faint stripped companion reaches the $3\sigma$-low orbit only for hosts below $\approx$\faintCross\,$\msun$.

Without the parallax-bias correction $a_0/\varpi$ rises to \aobsNoBias\,AU and the system is \dmagNoBias\,mag brighter. Even a 0.5-mag brighter system allows at most \alumBrightHalf\,AU above the gravity floor, so single companions, pairs and stripped stars fail by a larger margin. For the multiples below we repeated the joint light-and-gravity test without the correction, with the larger orbit, the brighter system and the larger host radius (\vaRnb\,$R_\odot$). Every multiplicity then fits worse: three stars are rejected at \vaThreeNb$\sigma$, and eight at \vaEightNb$\sigma$ instead of \vaEight$\sigma$.

For the main-sequence host, the result for one to three MS companions does not depend on the isochrones we use for the companions. The host's isochrone mass still enters, through the floor $M_2\geq\certIso\,\msun$ ($M_1\geq\MoneThreeLo\,\msun$). For that floor, Lean proves that a single MS star would emit at least \certKone\ times the whole $G$-band flux of the system, and that any division of the mass between two or three MS stars emits at least \certKtwo\ or \certKthree\ of it.

The proof assumes only that the flux of an MS star does not decrease with mass and is no lower than the mean dwarf sequence of \citet{PecautMamajek2013} at the tabulated masses. With every star 0.5\,mag fainter the floors are \certKoneR, \certKtwoR\ and \certKthreeR. All exceed \certLim, the share that $\kappa$ allows a companion without B-type He\,{\sc i} lines, $\beta<\lightLimit\,q/(1+q)$ for $q\approx1.7$--1.9 (Sect.~\ref{sec:rv}). The certificate does not cover undermassive hosts, for which three stars are excluded by the gravity and not by this proof. For more stars the floor falls below every limit, so light alone cannot exclude many faint ones.

\paragraph{Multiples: light and gravity together}
$N$ equal MS stars reach the simultaneous $3\sigma$-low photocentre only for host masses below \thrThree, \thrFour, \thrFive, \thrSix, \thrSeven\ and \thrEight\,$\msun$ for $N=3$ to 8. The joint value lowers these, e.g. to \thrSevenJ\ and \thrEightJ\,$\msun$ for $N=7$ and 8.
A joint test minimises the $\chi^2$ of photocentre and gravity over host mass, with an 8\% radius error (Table~\ref{tab:mult}). Its significances are nominal Gaussian equivalents of a $\chi^2$ in which the adopted gravity error is the larger term. Systematic errors need not have Gaussian tails, so we also give the deficit in $\log g$.
The joint test rejects three companion stars at \sigJThree$\sigma$ (\sigJThreeS$\sigma$ for 0.30\,dex). Its best host for them, \mThree\,$\msun$, would need $\log g=\loggThree$, \dexThree\,dex below the measured value. The test also rejects the faint stripped companion at \sigJStrF$\sigma$ (\sigJStrFS$\sigma$), with $\log g=\loggStr$, \dexStr\,dex low. It disfavours four stars at \sigJFour$\sigma$ (\sigJFourS$\sigma$), with a host of \mFour\,$\msun$, \dexFour\,dex low. Five to eight stars are not excluded by light and gravity alone.

In these models the host emits only $1-\beta$ of the light ($\beta=\selfRbetaLo$--\selfRbetaHi\ at the best-fitting solutions), so its radius is smaller than we assume. Using $R\sqrt{1-\beta}$ lowers the significances by $\leq0.3\sigma$, to \sigJThreeSR\ and \sigJStrFSR$\sigma$ for the triple and the faint stripped star at 0.30\,dex.
The best-fitting hosts weigh 0.6--3\,$\msun$ with $\log g\approx3.3$--4.0. Such a host is a star below the B star's measured gravity that would nevertheless rotate at $v\sin i=\vsini\,\kms$, pulsate like an SPB star and show no He\,{\sc ii}.

For the main-sequence host that the spectrum, luminosity, gravity and pulsations indicate ($M_1=\Mone\,\msun$), $N$ equal MS stars fall short of the observed $a_0/\varpi$ by \msSixMed, \msSevenMed\ and \msEightMed$\sigma$ for $N=6$, 7 and 8 with the system light fixed. With the host at its $3\sigma$-low isochrone mass (\MoneThreeLo\,$\msun$) and the system $2\sigma$ brighter, seven stars still fall short by \msSevenLoB$\sigma$ and eight by \msEightLoB$\sigma$. Around a main-sequence host, at least seven to eight companion stars are therefore needed. Unequal masses do not lower this number. Optimising the masses of six to eight stars freely, including members below \zamsMin\,$\msun$, gives the same largest photocentre as equal masses, and around the isochrone host the smallest number that reaches the simultaneous $3\sigma$-low orbit is \vaMinNms.

Mixed companions do no better. For the main-sequence host, one neutron star of up to 2.3\,$\msun$ plus up to four MS stars falls short by $\geq\mixOneNS\sigma$, and two (2.8\,$\msun$) plus four stars by \mixTwoNS$\sigma$. Only $\gtrsim$4\,$\msun$ of compact objects plus three or four stars comes within \mixThreeLo--\mixThreeHi$\sigma$ and fits around the $3\sigma$-low host of \MoneThreeLo\,$\msun$. Such a companion is itself mostly dark. Mixed remnant-plus-star companions, such as a neutron star and two MS stars, fit only around hosts of $\sim$0.9--2\,$\msun$. At our radius these hosts have $\log g\approx3.45$--3.75, 0.3--0.6\,dex below the measurement, as in the four- to six-star rows of Table~\ref{tab:mult}.

\begin{deluxetable}{ccccccc}
\tabletypesize{\footnotesize}
\tablecaption{Equal MS multiples against light and gravity\label{tab:mult}}
\tablehead{\colhead{$N$} & \colhead{$M_1^{\rm best}$} & \colhead{$\log g$} & \colhead{$\sigma_{0.20}$} & \colhead{$\sigma_{0.30}$} & \colhead{$\sigma_{\rm MS}$} & \colhead{$\sigma_{\rm MS}^{\rm low}$}}
\startdata
\input{multtable}

\enddata
\tablecomments{$M_1^{\rm best}$ ($\msun$) and $\log g$: host mass at the joint test's best solution and the gravity it needs at the measured radius (measured: \loggspec). $\sigma_{0.20}$, $\sigma_{0.30}$: joint light-and-gravity significance for a 0.20- and 0.30-dex gravity error. $\sigma_{\rm MS}$: shortfall of the photocentre for the isochrone host ($M_1=\Monemed\,\msun$), system light fixed; $\sigma_{\rm MS}^{\rm low}$: for the $3\sigma$-low host mass (\MoneThreeLo\,$\msun$) and a $2\sigma$ brighter system.}
\end{deluxetable}

\paragraph{Dynamics and TESS}
The \citet{MardlingAarseth2001} criterion for a subsystem orbited every \Porb\,d at $e=\ecc$ limits any luminous companion subsystem to $P\lesssim\PinMax$\,d ($a\lesssim\ainMaxRsun\,R_\odot$) for coplanar orbits at every host mass. For perpendicular orbits the limit is $\lesssim\PinMaxPerp$\,d. A 2+2 companion of four stars would then need both inner pairs below about \quadP\,d (\quadPperp\,d if all orbits are mutually perpendicular), and five or more stars a further level of hierarchy near contact.
For $N=8$ around the main-sequence host the companions are \hMstar-$\msun$ stars carrying 7.5\% of the $G$-band light, arranged as (2+2)+(2+2). The two quadruples must orbit each other within \PinMax\,d, the pairs within each quadruple within \hPquad\,d, and the four innermost pairs within \hPpair\,d. These innermost pairs, with $a\approx\hApair\,R_\odot$ and Roche lobes of \hRoche\,$R_\odot$, are four W\,UMa-like near-contact binaries. Such hierarchies are not forbidden, but they are contrived.

Such pairs would also vary ellipsoidally at twice their orbital frequency, 4.7--6.7\,d$^{-1}$. Between 2 and 3\,d$^{-1}$ the TESS periodogram holds combination frequencies and harmonics of the g modes. The strongest, \tessHFamp\,ppt at \tessHFf\,d$^{-1}$, is the sum of the modes at 1.079 and 1.306\,d$^{-1}$. Between 4.5 and 7\,d$^{-1}$, where the pairs would show, the highest peak is \teMaxBand\,ppt, below our detection threshold of \teLim\,ppt (4.5 times the median amplitude).

Each 0.43-d pair, diluted to its 1.9\% share of the light, would show \teAedge\,ppt seen edge-on \citep{MorrisNaftilan1993} and \teAi\,ppt if coplanar with the \incShort$^\circ$ outer orbit. A coplanar hierarchy of eight such stars is therefore excluded. We have not repeated the test for K dwarfs, whose signal is smaller. A randomly oriented pair escapes only within $\approx$\teImax$^\circ$ of pole-on, with $p\approx\tePone$, and four independent pairs escape together with $p\sim10^{\tePall}$. The orientations in a hierarchy need not be independent, and mutually inclined or retrograde hierarchies allow wider inner pairs, so we do not fold this test into the probability (Sect.~\ref{sec:disc}).

\paragraph{Infrared, spectra and impostor architectures}
A compact multiple that makes the photocentre orbit consists of F/G dwarfs carrying $\approx$7.5\% of the $G$-band light, which would brighten the system by \sedDGKsLo--\sedDGKsHi\,mag in $G-K_s$. We fitted the Gaia $G$ and $G_{\rm BP}-G_{\rm RP}$, 2MASS $JHK_s$ \citep{Skrutskie2006} and AllWISE W1, W2 \citep{Wright2010} photometry with a reddened 15\,500-K dwarf, with and without such a companion. The intrinsic colours are from \citet{PecautMamajek2013} and PARSEC, the extinction laws are those of \citet{WangChen2019} and \citet{Cardelli1989}, and $A_V$ is free. Gaia-band extinction coefficients are computed for each law and component by synthetic photometry through the DR3 passbands (for the B star $A_G/A_V$, $A_{BP}/A_V$, $A_{RP}/A_V=\kGhot$, \kBPhot, \kRPhot\ with \citealt{WangChen2019}).

There is no excess: the single star fits with $A_V\approx\sedAvSingle$, and W1 and W2 lie \sedWres\,mag below it, not above. The mid-infrared is photospheric too, with $W1-W3=\wOneThree\pm\wOneThreeErr$ and, for the undetected W4, $W1-W4<\wFourLim$. A dust-enshrouded luminous companion, which would re-radiate its light there, is therefore also excluded.

Composites with F5--G0 companions fit worse by $\Delta\chi^2=\sedDchiLo$--\sedDchiHi\ after scaling by the single-star fit quality, whose reduced $\chi^2$ of \sedRedLo--\sedRedHi\ comes from the mixed colour sources. They also need $A_V\approx\sedAvCompLo$--\sedAvCompHi, below the single-star value that matches the Gaia colour. We take the most permissive case as a likelihood factor of \sedLR\ for compact multiples (Sect.~\ref{sec:disc}). A5V companions with the same light are barely distinguishable by the SED ($\Delta\chi^2=\sedAfiveLo$--\sedAfiveHi), but at 5--10\% of the light they are one star, which the photocentre excludes. Five or more stars carrying 7.5\% are F8--G0 dwarfs.

Hot stripped stars show strong He\,{\sc ii} 4686, which is absent here (Sect.~\ref{sec:bstar}). We have not modelled its diluted strength, so we use this only as support. For companions without B-type He\,{\sc i} lines, $\kappa>\kappaTwoFive$ (97.5\%) independently limits the light to $\beta(1+q)/q<\lightLimit$--\lightLimitLines\ (Sect.~\ref{sec:rv}).

The known impostors with a stripped primary, LB-1 and HR 6819, have narrow-lined, slowly rotating stripped stars with low gravity and Be gainers with emission \citep{Shenar2020,Bodensteiner2020,ElBadryQuataert2021}. \bhoi\ shows the opposite: $v\sin i=\vsini\,\kms$, $\log g=\loggspec$, SPB pulsations and no emission.
The stripped stars in both systems also show CNO-processed gas at the surface, with nitrogen enhanced and carbon depleted \citep{Shenar2020,Bodensteiner2020}. Our spectra test this only weakly. C\,{\sc ii} 4267 has $\cnCratio\pm\cnCerr$ times the equivalent width of the solar-composition LTE model, so carbon is not strongly depleted, although the line is sensitive to non-LTE effects. Nitrogen is not constrained: N\,{\sc ii} 3995 is not detected ($\cnNew\pm\cnNerr$\,m\AA), and the conservative limit of \cnNlim\,m\AA\ is \cnNfac\ times the model line. We do not count this as evidence against a stripped host.

A Be + stripped-subdwarf binary is excluded on mass, because observed Be+sdO companions weigh $\approx$0.5--1.5\,$\msun$ \citep{Wang2021}, below the $f_M$ floor. More massive intermediate-mass stripped helium stars ($\approx$1--8\,$\msun$; \citealt{Drout2023,Gotberg2023}) are excluded, for the two mass--luminosity laws we adopt, by the photocentre-and-gravity test (Sect.~\ref{sec:lum}), and the absent He\,{\sc ii} 4686 is qualitative support only.

Injection tests detect a second star moving in antiphase above $\sim$\sbtwoLimitNarrow\ of the light if it has a narrow-lined B-type spectrum ($v\sin i=80\,\kms$), but only above $\sim$\sbtwoBroad\ if it is broad-lined (250\,$\kms$). These limits come from three trials each, with the template broadened from the observed spectrum and the primary velocities held fixed, so they are approximate.
A broad-lined hot companion is therefore excluded only by the photocentre. A single cool one, or a pair, is excluded by the photocentre and $\kappa$, and compact multiples of cool dwarfs are tested by the direct search of Sect.~\ref{sec:ss}.

\subsection{A search for a second spectrum}\label{sec:ss}
Light and gravity leave one family of luminous companions, the compact multiples (Sect.~\ref{sec:lum}). For each host mass, Table~\ref{tab:mult} takes the members that make the largest photocentre orbit. They are stars of \mtMlo--\mtMhi\,$\msun$ and \mtTeLo--\mtTeHi\,K that carry \mtBetaLo--\mtBetaHi\% of the $G$-band light, and they are the best-fitting members, not the only ones. We therefore mapped the whole family: 3 to 12 equal dwarfs of 0.5--2\,$\msun$ on the mean dwarf sequence of \citet{PecautMamajek2013}. The host mass is free and the host radius is reduced to $R\sqrt{1-\beta}$. The innermost pairs are required to stay detached when each level of the hierarchy has a period 4.7 times that of the level below it and the outermost sits at the stability limit.

Within $2\sigma$ of the photocentre and the gravity together, the family consists of \famNlo\ to \famNhi\ stars of \famMlo--\famMhi\,$\msun$ that carry \famBetaLo--\famBetaHi\% of the light. Their hosts weigh \famHostLo--\famHostHi\,$\msun$ and have a gravity \famDexLo--\famDexHi\,dex below the measured one. No member has a main-sequence host, and none has stars hotter than 7200\,K. The faint end matters most. Eight K dwarfs of \famKm\,$\msun$ carry only \famKbeta\% of the light and fit at \famKsig$\sigma$ (\famKsigS$\sigma$ for a 0.30-dex gravity error) around a \famKhost-$\msun$ host with $\log g=\famKlogg$.

Hotter stars are brighter for their mass, so they need more light and a lighter host. In the test of Table~\ref{tab:mult} with the members restricted in temperature, stars of $\geq7500$\,K carry \mtWarmBetaLo--\mtWarmBetaHi\% of the light and are disfavoured at $\geq\mtWarmSig\sigma$ ($\geq\mtWarmSigS\sigma$ for 0.30\,dex). A stars of $\geq8500$\,K carry \mtHotBetaLo--\mtHotBetaHi\%, need a host of at most \mtHotMone\,$\msun$ with $\log g$ at least \mtHotDex\,dex below the measured value, and are rejected at $\geq\mtHotSig\sigma$ ($\geq\mtHotSigS\sigma$). Any of these companions would add a second, cooler line system to the spectra, moving in antiphase to the B star. A dark companion adds none.

\paragraph{Method} We fitted all 12 spectra at once over 4200--6750\,\AA, outside the B star's lines, the interstellar lines and the telluric bands, with
$1-S_e(\lambda)=b\,f(\lambda)\,T(\lambda;v_{2,e})+c\,D_{\rm B}(\lambda;v_{1,e})+s_e\,T_\odot(\lambda;-v_{{\rm b},e})+{\rm const}$.
Here $S_e$ is the normalised spectrum of epoch $e$, and $D_{\rm B}$ the line depths of the 15\,500-K BOSZ model at the B star's velocity $v_{1,e}$. The term $T$ holds those of a cooler BOSZ template \citep{Meszaros2024}, broadened by a rotational kernel of 20--400\,$\kms$ and placed at the companion's velocity $v_{2,e}$ for a mass ratio of 8.8/4.6. The factor $f(\lambda)$ is the template's share of the light at each wavelength for a $G$-band share $\beta$, so $b=1$ if the tested companion is present and $b=0$ if it is absent. The template passes through the same continuum normalisation as the spectra.

The third term is sky light. Twilight and moonlight add a solar spectrum at rest at the observatory, which in the barycentric frame of the archive sits at minus the barycentric correction $v_{{\rm b},e}$, and each epoch has its own amplitude $s_e$. The term is needed. One exposure, taken with the Sun $13^\circ$ below the horizon, carries a solar spectrum at \skyAmpA\% of the continuum (\skyZA$\sigma$), and another, taken near full Moon, carries one at \skyAmpB\% (\skyZB$\sigma$). This sky light is not a companion. It does show that the method finds a narrow-lined spectrum of a few per cent in a single exposure.

The null distribution of $b$ comes from \ssNnull\ fits with the template displaced by 300--5000\,$\kms$ to either side, on a regular grid. Neighbouring displacements are correlated, and the autocorrelation leaves \ssNeffLo--\ssNeffHi\ independent values per template. The null scatter is therefore known to about \ssSdErr\% at worst. Its tail is not measured, and the largest null value is \ssNullMax\ times the scatter. We quote amplitudes in units of the null scatter and write them as $\sigma$, but they are not Gaussian probabilities. For the injection test we multiplied the companion's lines into the real spectra at $b=1$ and repeated the fit. We call a case excluded if the injected companion is recovered at $\geq5\sigma$ and the observed $b$ lies below $3\sigma$, a rule fixed before the first search.

The fit was revised after internal review. Its first version had no sky term, did not normalise the template like the data, which halved the recovered amplitudes, and took its null from displacements below 1500\,$\kms$. All numbers here are from the revised fit.

\begin{deluxetable}{lccccccc}
\tabletypesize{\footnotesize}
\tablecaption{Search for a second line system in the 12 HERMES spectra\label{tab:ss}}
\tablehead{\colhead{Companion} & \colhead{$T_{\rm eff}$} & \colhead{$\beta$} & \colhead{$v_{\rm b}$} & \colhead{$z_{\rm obs}$} & \colhead{$z_{\rm inj}$} & \colhead{Limit} & \colhead{Result}}
\startdata
\input{sstable}

\enddata
\tablecomments{$T_{\rm eff}$ (K) of the template; $\beta$ (\%): share of the $G$-band light of the injected companion; $v_{\rm b}$ ($\kms$): rotational broadening; $z_{\rm obs}$: observed amplitude minus the null mean, in units of the null scatter; $z_{\rm inj}$: the same for the spectra with the companion injected; Limit (\%): $3\sigma$ upper limit on the $G$-band share of such a line system; Result: by the rule of Sect.~\ref{sec:ss}. $^{a}$ Lines of a [M/H] $=-1$ model injected and the solar-metallicity template fitted.}
\end{deluxetable}

\paragraph{F and G dwarfs} Table~\ref{tab:ss} lists the results. For 6000--6500-K templates that carry 7.5\% of the light and are broadened by up to 250\,$\kms$, the injected companion is recovered at \ssFlo--\ssFhi$\sigma$. This range includes two runs, not in the table, in which the injected and the fitted templates differ by 500\,K. The observed amplitudes of these runs are at most \ssZfgHi$\sigma$. The $3\sigma$ limit on a 6000-K system broadened by up to 250\,$\kms$ is \ssLimLo--\ssLimHi\% of the $G$-band light (Table~\ref{tab:ss} lists the 400-$\kms$ case). At 400\,$\kms$ the injection is recovered at \ssFfour$\sigma$. A system with 4.5\% of the light is recovered at \ssFaintLo--\ssFaintHi$\sigma$. Metal-poor companions have weaker lines. With the lines of [M/H] $=-0.5$ and $-1$ models injected and the solar template fitted, the recovery is \ssMpHalfLo--\ssMpHalfHi\ and \ssMpOneLo--\ssMpOneHi$\sigma$.

A single broadened template simplifies a hierarchy in which every star moves. We therefore injected physical hierarchies of eight stars arranged as (2+2)+(2+2), with all three levels of orbital motion. For 1.1-$\msun$ stars these are the stars of the four inner pairs (\hierPone\,d, \hierVone\,$\kms$ each), the pairs about the centre of their quadruple (\hierPtwo\,d, \hierVtwo\,$\kms$) and the two quadruples about each other (\hierPthree\,d, \hierVthree\,$\kms$). Each star rotates synchronously, at \hierVrot\,$\kms$ at its equator.

The orbits are all edge-on, all coplanar with the outer orbit, or oriented at random, with \hierN\ realisations of the phases in each case, and the fit uses the single template broadened by 150 or 250\,$\kms$. Eight 1.1-$\msun$ stars (\famFbeta\% of the light) are recovered at $\geq\hierFmin\sigma$ in every realisation, and at $\geq\hierFmpMin\sigma$ with the lines of the [M/H] $=-0.5$ model. Eight 1.0-$\msun$ stars (\famGbeta\%) are recovered at $\geq\hierGmin\sigma$. The spectra therefore exclude eight-star hierarchies of dwarfs of $\geq\famGm\,\msun$. We also injected seven stars, as a (2+2)+(2+1) hierarchy. Seven 1.05-$\msun$ stars (\hierSevFiveBeta\%) are recovered at $\geq\hierSevFiveMin\sigma$, but seven 1.00-$\msun$ stars (\hierSevBeta\%) only at $\geq\hierSevMin\sigma$, at $\geq\hierSevTwoFifty\sigma$ with the 250-$\kms$ template, and at $\geq5\sigma$ in at least \hierSevFrac\% of the realisations, so by our rule they are not excluded. Six-star members carry at least \famSixBeta\% of the light, more than the excluded seven-star case, and were not injected. Late-G members are not excluded either. With the same 6000-K template, whose lines are weaker than theirs, so that the recovery is conservative, eight 0.95-$\msun$ stars (\hierLgBeta\%) are recovered at $\geq5\sigma$ in every coplanar realisation but edge-on at a median of only \hierLgEdgeLo--\hierLgEdgeHi$\sigma$ ($\geq5\sigma$ in at most \hierLgEdgeFrac\% of the realisations). Eight 0.90-$\msun$ stars (\hierLnBeta\%) are recovered at \hierLnLo--\hierLnHi$\sigma$. The observed amplitudes are at most \hierLgObs$\sigma$.

\paragraph{K dwarfs} The spectra do not exclude the faint end of the family, which runs from these G-dwarf members to K dwarfs. As a single broadened template, a 5000-K system with \famKbeta\% of the light is excluded at \ssKa\ and \ssKb$\sigma$ for 75 and 150\,$\kms$, but is recovered at only \ssKc$\sigma$ for 250\,$\kms$. In the physical injection of eight \famKm-$\msun$ dwarfs the recovery is \hierKlo--\hierKhi$\sigma$, and it reaches $5\sigma$ in at most \hierKfrac\% of the realisations. Seven or eight K or G dwarfs of \famSmLo--\famSmHi\,$\msun$ therefore remain possible as far as these spectra go. They would carry \famSbetaLo--\famSbetaHi\% of the light around a host of $\approx$\famShostLo--\famShostHi\,$\msun$. The best fit, \famSN\ stars of \famSm\,$\msun$ with \famSbeta\% of the light, is within \famSsig$\sigma$ of the photocentre and gravity, and its host would need a gravity \famSdex\,dex below the measured one. For the K dwarfs of \famKm\,$\msun$ the host would have $\log g\leq\famKlogg$, below the HERMES value and below every variant of the LAMOST fit ($\geq\lamLoggMinAll$), and both of these gravities rest on the same LTE models. We have not tested these hierarchies against the infrared colours or the TESS photometry, nor their dynamical stability beyond the period ratio assumed here.

Around the main-sequence host the route is narrower. If the unseen mass is at its $3\sigma$-low value of \MtwoAthreelo\,$\msun$, \hkNlowWord\ K dwarfs of \hkMlow\,$\msun$ carry \hkBetaLow\% of the light. At the median mass of \MtwoAmed\,$\msun$, staying below \ssLimHi\% of the light takes \hkNmedWord\ dwarfs of \hkMmed\,$\msun$ and so four levels of hierarchy. With a period ratio of at least 4.7 between levels the innermost pairs would have periods of at most \hkPin\,d, shorter than their contact period of \hkPcontact\,d.

\paragraph{Hotter stars} An 8500-K system with 12\% of the light is excluded at \ssAa, \ssAb\ and \ssAc$\sigma$ for 75, 150 and 250\,$\kms$. One with the 21\% that such stars need is excluded at \ssHotA\ and \ssHotB$\sigma$ for 250 and 400\,$\kms$. For 7500\,K the injections are recovered as well, at \ssWarmC$\sigma$ for 10\% and 250\,$\kms$. At this temperature, however, the observed amplitude itself reaches \ssHotZhi$\sigma$, the threshold of our rule, so two of the 7500-K cases are inconclusive.

The positive amplitudes of the 7500--8500-K templates, \ssHotZlo--\ssHotZhi$\sigma$, are not a companion in antiphase. The same templates moved with the B star give as much or more, \ssHotInLo--\ssHotInHi$\sigma$. Most likely they pick up weak lines of the B star that our B-star model lacks. A template this broad cannot tell the two velocities apart. With the window extended to 4000\,\AA\ the observed amplitude is negative ($\ssAextObs\sigma$) and the injections are recovered at $\leq\ssAext\sigma$, so that variant is inconclusive.

The search therefore leaves three gaps. The first is hierarchies of K and G dwarfs carrying $\leq\famSbetaHi\%$ of the light, and the second is A-type stars of about 7500\,K with lines broadened to $\sim$250\,$\kms$, which light and gravity disfavour at $\geq\mtWarmSig\sigma$. The third is companions that we did not test, with lines weaker than at [M/H] $=-1$ or broadened beyond 400\,$\kms$.

\paragraph{He\,{\sc ii} and limits of the test} In the stacked spectrum in the B star's frame, He\,{\sc ii} 4686 has an equivalent width below \heiiEWlo--\heiiEWhi\,m\AA\ for half-widths of 2 and 4\,\AA. These are conservative $3\sigma$ limits, $|{\rm EW}|+3\sigma$. If a hot stripped companion had a line of 1.0--0.3\,\AA, it would carry less than \heiiBetaLo--\heiiBetaHi\% of the light. That line strength is an assumption, so this limit supports the photocentre argument and does not replace it.

The templates are LTE models with a rotational kernel. Faint companions are hard to find in the few, broad lines of a hot star \citep{Shahaf2026}, and this search instead uses the many narrow lines of a cool companion, outside the B star's lines. All 12 spectra are DPAC's and cover \rvSpanCyc\ of a cycle.

\subsection{X-ray, radio and imaging limits}\label{sec:mm}
A BH accreting the weak wind of a mid-B dwarf ($\dot M\sim10^{\mdotWindLo}$--$10^{\mdotWindHi}\,\msun$\,yr$^{-1}$) by Bondi--Hoyle capture at this separation would emit $L_X\sim10^{\xrayPredLo}$--$10^{\xrayPredHi}$\,erg\,s$^{-1}$ for radiative efficiencies of $10^{-4}$--0.1.
This is far below the ROSAT $3\sigma$ limit of $10^{\xrayUL}$\,erg\,s$^{-1}$, so the non-detection neither supports nor disfavours a BH.
The LOFAR Two-metre Sky Survey \citep[LoTSS;][]{Shimwell2022} gives $<\lotssUL$\,mJy at 144\,MHz ($3\sigma$).
The DR4 residual image shows no companion brighter than $\Delta G=\riContrast$ at 0.3\arcsec\ or $\riContrastOne$ at 1\arcsec, both conservative $5\sigma$ contrasts. These limits exclude wide MS companions above \riMassExcl\,$\msun$ at $\sim$\riSepAU\,AU.
The relative orbit, with a semi-major axis of $\approx$\arelMas\,mas, lies far inside the smallest separation that the image probes, 150\,mas.

\section{Discussion}\label{sec:disc}
\paragraph{Probability} We use the class-probability scheme that we applied to all 29 uncertain DR4 rows, of which only this source is presented here. In this scheme, alternatives compete with a dark companion. They are (A) a stripped host with a MS gainer, (B) a hot stripped companion, (C) an inner MS pair, (D) a single luminous MS companion, and (E) a spurious orbit, or a wrong $a_0$, $K$ or parallax.

For \bhoi\ we add (F) a compact luminous multiple, the only luminous configuration that the photocentre and gravity do not exclude (Sect.~\ref{sec:lum}). From light, gravity and the SED its likelihood ratio is \LRF. This ratio is the most permissive joint light-and-gravity result for $N=5$--8, \LRFlg, times the most permissive SED factor, \sedLR. The second-spectrum search removes the members of this class that carry $\geq\famGbeta\%$ of the light, but not the fainter hierarchies of K and G dwarfs (Sect.~\ref{sec:ss}), so we do not lower the ratio. The improbability of class F, a hierarchy of that many stars inside $\sim$11\,d around a star that looks like a single B6 dwarf, enters only through its prior.

Table~\ref{tab:pbh} lists the likelihood ratios and the priors, which are a stated judgement, not a population model. The result is a heuristic class score, not a full evidence calculation with common nuisance parameters. Two of its ratios are assumptions rather than calibrated likelihoods. The class-F ratio is a product of separately maximised factors that share the system photometry, so it is not a joint likelihood ratio. Setting it to 1, as if light, gravity and SED did not disfavour class F at all, gives a baseline of \PBHlrFone. The class-E ratio covers a spurious orbit, which predicts no RV signal at this period and phase. Class E, however, also contains a real orbit with a biased $a_0$, $K$ or parallax, which the RVs need not reject. With $\mathrm{LR}_E=0.3$ or 1 instead of \LREours, the baseline gives \PBHlrEthree\ or \PBHlrEone.

The baseline prior, with a dark weight of 0.28 (Table~\ref{tab:pbh}), gives $P({\rm BH})=\PBHlaneOurs$, and an optimistic prior with a dark weight of 0.62 gives \PBHaltOurs. We applied three changes one at a time. Flooring the final ratios of the excluded classes A, C and D at 0.1, instead of 0.03 on their light factor, gives \PBHfloor, and dropping the $\kappa$ item gives \PBHnokappa. A sceptical prior (dark 0.08, A 0.15, B 0.02, C 0.45, D 0.15, E 0.15, F 0.10) gives \PBHsceptic. Single variants therefore span \PBHrangeLo--\PBHrangeHi, and all three together give \PBHcombLo\ (\PBHcombK\ if class F is also represented by the surviving hierarchies, as below).

The new tests move these numbers little, and in both directions. If class F is represented by the hierarchies that the spectra do not exclude, with the light-and-gravity ratio of their best member, \LRFk, and no SED factor, which we computed only for F/G companions, the baseline falls to \PBHk\ and the sceptical prior gives \PBHkSceptic. If instead the spectral search is taken to exclude the whole class, as it does its brighter members, the baseline rises to \PBHv. The score therefore still depends on the prior of the compact multiple. The score's largest other term is E, a wrong orbit, with \postE\ under the baseline prior, against \postC\ for C and \postF\ for F. Without the 0.03 floors on classes C and D, which the joint test rejects at $>7\sigma$ ($>6\sigma$ for 0.30\,dex), the baseline prior gives \PBHnoFloor.

Four loopholes remain. The first is a hierarchy of seven or eight K or G dwarfs around a host of $\approx$\famShostLo--\famShostHi\,$\msun$, which needs a gravity \famSdex\,dex or more below the measured one and escapes the spectral search. The second is a hot or very broad-lined multiple in the gaps of that search (Sect.~\ref{sec:ss}), and A stars also need a host at least \mtWarmDex\,dex below the measured gravity. The third is the period, which rests on \gaia\ alone. The RVs agree with the DR4 phase and scale but do not measure $P$, and alone they prefer \rvoPbest\,d (Sect.~\ref{sec:rv}). The fourth is the parallax significance, which is below the DR3 threshold (Sect.~\ref{sec:astro}).

A dark companion at the $3\sigma$ lower limit of \MtwoAthreelo\,$\msun$ is a black hole unless it is an unseen subsystem of three or more neutron stars or massive white dwarfs, which we regard as negligible. On the stripped-host branch the dark mass is lower. Its median is \stripMa, \stripMb\ and \stripMc\,$\msun$ for hosts of 0.5, 1 and 2\,$\msun$. Its $3\sigma$ lower limit is \stripFa, \stripFb\ and \stripFc\,$\msun$, which for the lighter hosts two neutron stars could also supply. $P({\rm BH})$ is therefore the probability of a dark companion.

The system's height above the plane, discussed below, would suit an older, undermassive host better than a $\approx$\ageMed-Myr B star (median isochrone age). The gravity, rotation and pulsations point the other way, and we do not weight the height. For comparison, \citet{Janssens2026} expect 20--30\% contamination of OB+BH candidates by double main-sequence and stripped-star binaries, a figure that excludes hierarchical triples. The probability is context for the tests above, not a result of its own. It is a judgement within this range, and the decisive observations of Sect.~\ref{sec:next} would replace it with a measurement.

\begin{deluxetable}{lccc}
\tabletypesize{\footnotesize}
\tablecaption{Class probabilities for \bhoi\label{tab:pbh}}
\tablehead{\colhead{Class} & \colhead{LR} & \colhead{Baseline} & \colhead{Optimistic}}
\startdata
dark & 1 & \priLaneDark & \priAltDark \\
A (stripped host) & \LRA & \priA & \priA \\
B (stripped comp.) & \LRB & \priB & \priB \\
C (inner pair) & \LRC & \priLaneC & \priAltC \\
D (MS comp.) & \LRD & \priD & \priD \\
E (spurious) & \LREours & \priE & \priE \\
F (compact multiple) & \LRF & \priFlane & \priFalt \\
\enddata
\tablecomments{LR: likelihood ratio against `dark'; Baseline, Optimistic: the two priors. LRs: A, C, D from the photocentre/light budget (floor 0.03 for model systematics) and the eccentricity (A); B from the mass posterior; E from the raw-epoch vetting (0.7) and $\kappa$ with our RVs (\LREdpac\ with DPAC's). F from the joint light-and-gravity test and the SED (Sect.~\ref{sec:lum}); the second-spectrum search does not change it (Sect.~\ref{sec:disc}). Priors are relative weights. For E we take $\kappa$ uniform in 0--3 and leave out the phase match. This is conservative for a spurious orbit, but not calibrated for a real orbit with biased elements (Sect.~\ref{sec:disc}). Posteriors: $P({\rm BH})=\PBHlaneOurs$ (baseline), \PBHaltOurs\ (optimistic).}
\end{deluxetable}

\paragraph{Significance} No `solid' DR4 BH has a luminous companion above 2.2\,$\msun$ (Gaia BH17, an A0-type star with $(G_{\rm BP}-G_{\rm RP})_0\approx0$; from the DR4 table). The solid BHs Gaia BH6 and BH10 have hot-subdwarf companions of $\sim$0.45\,$\msun$, and the previously published Gaia BHs have Sun-like or lower-mass companions \citep{ElBadry2023a,ElBadry2023b,GaiaBH3}.

A preprint by \citet{Janssens2026b} reported that RVs confirm nine of the 23 OB+BH candidates of \citet{Janssens2026}, with late-O to mid-B hosts of fitted $\log g=2.2$--3.8 and evolutionary masses of 6.8--28\,$\msun$. The authors withdrew it on 2026 December 14, noting that community feedback requires adjustments that may affect the conclusion. The 23 candidates, which include a B2\,Ve and a B3\,IV star, are therefore unconfirmed at present.

From SDSS-V RVs, \citet{MullerHorn2026} limit the fraction of massive ($\geq10\,\msun$) OB stars with a close BH companion to $\lesssim3\%$. Other DR4 work on hot stars bears on this system only as context: a DR4 orbit for the B[e] binary AS\,386, whose companion is a BH candidate \citep{WenAS2026}; population models of OB+BH binaries \citep{LopezOller2026}; and the multiplicity of OB stars \citep{GaiaDR4Massive2026,Vrancken2026}. \citet{Liu2026} list six more high-priority candidates among SDSS-V hot-star targets. Of the other `uncertain' DR4 rows with hot hosts, \citet{An2026} confirm the orbits of two with RVs (Sect.~\ref{sec:rv}), and neither is shown to hold a BH.

Versions 1 and 2 of this paper said that \bhoi, if confirmed, would be the first \gaia\ BH with a B-type main-sequence companion and the most massive luminous star in a confirmed \gaia\ astrometric BH binary. With these candidates under study by others, neither statement can be established, and we withdraw both. What remains true is narrower. The host of \bhoi, a B6 dwarf of \Monemed\,$\msun$ with $\log g=\loggspec$, is more massive than the companion of any solid DR4 BH. Its companion mass is close to the 8-$\msun$ peak that \citet{Shariat2026} finds for the DR4 dormant BHs with solar-type companions, and within the 7--10-$\msun$ concentration that \citet{Chattopadhyay2026} model for the DR4 BH masses. Among DR4 compact companions of main-sequence stars of up to 2.2\,$\msun$, \citet{Shui2026} find none between $\approx$2.3 and $\approx$6.4\,$\msun$. The host of \bhoi\ is outside their sample, and the median mass of its companion lies above that gap.

We checked the full texts of the DR4 BH papers \citep{GaiaDR4BH2026,An2026,Qi2026,Janssens2026,WenLiao2026,Liu2026,Shariat2026} and of the first version of \citet{Janssens2026b}, the arXiv listings, Zenodo records and SIMBAD, and ran an ADS full-text search for the names of the source (2026 December 16). Apart from the works cited in the Introduction and the two checks described below, none names it.

Its $\sim$\MonemedB:\MtwoAmed\ mass ratio and \PorbShort-d orbit pose a formation problem like that of Gaia BH1 and BH2 \citep{ElBadry2023a,ElBadry2023b}. A progenitor massive enough to leave an \MtwoAmed-$\msun$ BH would have engulfed a \arelAU-AU orbit.
The orbit's $e=\ecc$ argues against the circular post-mass-transfer impostors.

\paragraph{Height and motion} The system lies \zgal\,pc above the plane with a disc-like peculiar velocity (\vpec\,$\kms$, with $\gamma=\gammaRV\pm\gammaRVerr\,\kms$ including the zero-point uncertainty) and $v_z=\vzNow\,\kms$, so it is near the top of its vertical orbit.

We integrated its orbit backwards for draws of the parallax (with the zero-point error), proper motion, $\gamma$ and isochrone age. The model is MWPotential2014-like \citep{Bovy2015}, rescaled to a circular velocity of 229\,$\kms$ \citep{Eilers2019}, with $R_0=8.122$\,kpc \citep{GRAVITY2018} and the Sun 20.8\,pc above the plane \citep{BennettBovy2019}. The system crossed the plane \kickCross\,Myr ago at $|v_z|=\kickVz\,\kms$ (\kickVzLo--\kickVzHi, 5--95\%). We also tried a four-component model \citep[the MilkyWayPotential of][]{PriceWhelan2017} with its forces scaled by 0.9--1.1, and a local disc model matching \citet{BovyRix2013}. In these other Galactic models the crossing speed is \vzPlaneBlo--\vzPlane\,$\kms$. For the main-sequence host and its isochrone age, that is about four times the $\approx6\,\kms$ vertical velocity dispersion usually adopted for young B stars. Without a velocity change after its birth, the star would have formed within 100\,pc of the plane in only \kickPbirth\ of the draws.

As has been done for black-hole X-ray binaries \citep{Repetto2012,Atri2019}, we compared two descriptions of the system when the black hole formed, \kickTprogLo--\kickTprogHi\,Myr after the star's birth. The first is an undisturbed young disc star, with a Gaussian birth layer of 50\,pc and Gaussian velocity dispersions of 10, 8 and 6\,$\kms$ in the radial, azimuthal and vertical directions. The second is the same star given a velocity change, in a random direction, of the size that the orbit allows (below). If that Gaussian dispersion holds, the change is preferred by a likelihood ratio of $\sim$\kickLR\ ($\ln{\rm LR}=\kickLnLR$). Across \kickNrob\ variants of frame, potential, distance, systemic velocity, age, birth layer, progenitor lifetime and orbit-side priors, $\ln{\rm LR}$ stays between \kickRobLo\ and \kickRobHi. The preference rests on the assumed velocity distribution of young stars. It falls to $\sim$\kickLRszNine\ for a vertical dispersion of 9\,$\kms$, to \kickLRwalkLo--\kickLRwalkHi\ if 3--10\% of young B stars are walkaways \citep{Renzo2019}, and to $\sim$\kickLRold\ for an older, stripped host of 100--500\,Myr.

The orbit allows a change of this size. If $e$ was set by an impulsive collapse in a circular orbit with a natal kick, the kick is \kickW\ (\kickWlo--\kickWhi)\,$\kms$ and the systemic recoil \kickVsys\ (\kickVsysLo--\kickVsysHi)\,$\kms$ (5--95\%), against the \kickDv\ (\kickDvLo--\kickDvHi)\,$\kms$ that the motion requires. Here the kick has a flat prior up to 600\,$\kms$, weighted by survival and by the observed $P$ and $e$. Without a kick, $e=\ecc$ implies that \recoilDm\,$\msun$ was lost and that the system recoiled at \recoilV\,$\kms$ (\recoilLo--\recoilHi\,$\kms$; \citealt{Blaauw1961}).  The motion alone does not distinguish these. The kick scores $\ln{\rm LR}=\kickLnLR$, mass loss without a kick \kickLnBl, and ejection from the birth cluster within 3\,Myr of birth \kickLnEj.

If the change came from the black hole's formation, the likelier timing (\kickBranch\% of the weight) puts it \kickTkick\,Myr ago and makes the B star $\approx$\kickAge\,Myr old, at the young end of its isochrone range (\ageLo--\ageHi\,Myr, 16--84\%). The rest of the weight puts it about \kickTkickOld\,Myr ago, beyond the 84th percentile of the isochrone age.

\paragraph{What rests on DPAC's data} The astrometric orbit, and hence $f_M$ and the light-budget argument, come from \gaia\ DR4. Our raw-epoch refit re-analyses the same transits. The RV amplitude, $\kappa$, the phase test, $v\sin i$, $\log g$ and the SB2 limits come from the 12 HERMES spectra that DPAC obtained. Our measurement is independent in method but not in data. It uses a leave-one-out cross-correlation over eight windows, and line-by-line amplitudes in which six of the seven lines are not DPAC's.

We searched for RVs from other sources. For each archival epoch we predict the velocity from draws of the DR4 covariance weighted by our 12 RVs, with $\gamma$ and $K$ fitted for each draw. LAMOST gives one epoch \citep[][$\lamRV\pm\lamErr\,\kms$]{Qi2026}. The prediction is $\lamPred\,\kms$ ($\lamPredLo$ to $\lamPredHi$, 16--84\%), only $\lamOffGamma\,\kms$ from $\gamma$ at that phase. In this section $\gamma=\arpGamma\,\kms$ is the median systemic velocity of these draws, whereas Table~\ref{tab:sys} gives $\gammaRV\pm\gammaRVerr\,\kms$ from the fit at fixed elements, including the zero-point uncertainty; the two agree within $1\sigma$. The published value lies $\lamZorbQi\sigma$ above the prediction and $\lamZgamQi\sigma$ below $\gamma$, before the $\sim$\jitOurs-$\kms$ jitter that the HERMES RVs show. The published value lies between the two and does not constrain $K$.

The LAMOST DR12 catalogue lists a different velocity for the same spectrum, $\lamPipe\pm\lamPipeErr\,\kms$ from the pipeline redshift, as \citet{Fazal2026} noted. We therefore measured the public spectrum ourselves. The template was the mean HERMES spectrum of the star, smoothed to the LAMOST resolution and fitted in \lamNwin\ line windows. The weighted mean is $\lamOurs\pm\lamOursErr\,\kms$ ($\lamOursB\pm\lamOursBErr\,\kms$ with the LTE model as template). The windows scatter by \lamWinSd\,$\kms$ and their median is $\lamOursMed\,\kms$. The error excludes the LAMOST wavelength scale. Our value agrees with \citet{Qi2026} ($\lamZqi\sigma$) and is far from the pipeline value. We have not reproduced the pipeline and cannot say why it differs. Our value lies $\lamZorb\sigma$ above the orbit's prediction and $\lamZgamma\sigma$ from $\gamma$, so taken alone it mildly prefers no offset from $\gamma$.
The same spectrum gives the gravity of Sect.~\ref{sec:bstar}, and we have not fitted its temperature or $v\sin i$.

The SDSS-V BOSS spectrum ($-27.2\pm6.6\,\kms$; \citealt{An2026}) is now dated by SDSS DR20 to MJD \bossMJD, 2024 December 15 (UT). It is a single \bossExp-s exposure taken near full Moon, in a field that the survey flags as bad, and the survey pipeline's own redshift for it is $\bossPipe\pm\bossPipeErr\,\kms$. Its orbital phase, \bossPhase, lies outside both HERMES phase intervals. The prediction is $\bossPred\,\kms$ ($\bossPredLo$ to $\bossPredHi$), $\bossOff\,\kms$ above $\gamma$. The measured value lies \bossZorb$\sigma$ below the prediction and \bossZconst$\sigma$ from $\gamma$. It is the only RV at a new phase, and at this precision it separates neither. Both archival velocities lie nearer to $\gamma$ than the orbit predicts. They are consistent with the orbit and with a constant velocity, and they add no independent confirmation.

We re-measured the \rvsN\ \gaia\ RVS epoch spectra ourselves against a synthetic template. A variant with an iterative (median-stack) template reproduces the DR4 epoch RVs of a bright control star with slope 1.00. At signal-to-noise 4--9 per pixel, the synthetic-template fit to this source (\rvsNused\ of \rvsN\ epochs used) gives $|K|=\rvsK\pm\rvsKerr\,\kms$ (rms of the residuals \rvsRms\,$\kms$), which is uninformative.

LAMOST DR12 holds one low-resolution spectrum, that of \citet{Qi2026}, of class B6, taken on 2023 December 8 at phase \lamPhase, and its fibre carries a pipeline mask flag. SDSS DR20 holds the BOSS visit and no other spectrum, APOGEE DR17 holds none, and GALAH and RAVE do not reach $\delta=+75^\circ$. The Mercator archive holds only the 12 HERMES spectra used here, and the star never rises at the ESO sites.

Independent of DPAC are the TESS pulsations, the 2MASS and WISE photometry, and the LAMOST B6 class and H$\alpha$ absorption \citep{Qi2026}. The DR4 GSP-Phot and FLAME parameters are DPAC products, independent of the HERMES spectra.

\paragraph{Checks by others} Two analyses of this source by others have appeared since version 1. Both use the DR4 astrometry and RVs from DPAC's spectra, so they are independent in method, not in data. \citet{Pinho2026} refitted the DR4 epoch astrometry with a correlated-noise model. That refit finds the period unique and the orbit stable in every bootstrap resample of the visits. With our He\,{\sc i} amplitude, which that work takes from this paper, the claim survives the amended set of tests of that work. Under the set of tests fixed beforehand it was undecided, because \gaia\ has no RV for this star.

\citet{Fazal2026} recovered the orbit from a blind refit of the epoch astrometry, with $P=141.48$\,d, and their period search with no DR4 input gives 141.3\,d. That analysis also measured $K/K_{\rm pred}=0.93$ (0.80--1.10) from DPAC's 14 RVs. The same analysis notes the LAMOST pipeline velocity discussed above and attributes the difference to a template mismatch at $v\sin i\approx\vbroadGaia\,\kms$. That figure is the DR4 \texttt{vbroad}, which is not the star's rotation (Sect.~\ref{sec:bstar}).

\section{Decisive observations}\label{sec:next}
\begin{enumerate}
\item High-resolution RVs (signal-to-noise $\gtrsim$50) at $\gtrsim$15 epochs over a full \PorbShort-d cycle, including periastron. The periastron of \nextPeriA\ has passed. The next two fall on \nextPeriB\ ($\pm\periErrB$\,d) and \nextPeriC\ ($\pm\periErrC$\,d), where the errors are propagated with the DR4 covariance of $P$ and $T_p$. The spectrograph should be independent of the DPAC data. These RVs need $\sim$1\,h per epoch on a 1--2-m telescope or $\sim$10\,min on a 4-m-class echelle at $V\approx11.8$.

If the $\sim$\sigCommon-$\kms$ line-common scatter is pulsational, it persists at any signal-to-noise. With $\sim$\campSigEp\,$\kms$ per epoch these RVs would determine $K$ to $\sim$\campFiveKpct\% ($\pm\campSigK\,\kms$). Reaching $\sim$1\% needs the g modes modelled. The campaign would also give an RV-only $P$, $e$, $\omega$ and $T_p$ to compare with the astrometric elements, which would end the reliance on \gaia\ for the period. Disentangling the spectra would set deep limits on a second spectrum, including the K-dwarf hierarchies and the broad-lined systems that Sect.~\ref{sec:ss} does not reach. The spectra should be taken in dark time, away from twilight, or with a sky fibre. No archive holds such data (Sect.~\ref{sec:disc}).

Because $\sin i$ is known only to \incPct\%, the parallax-free mass would still be uncertain by $+\campFiveHi$/$-\campFiveLo$\%, and by $+\campHi$/$-\campLo$\% even at 1\,$\kms$ per epoch, in our simulation of the campaign. A 10\% mass needs the DR5 inclination.
\item \gaia\ DR5 epoch astrometry (10.5-yr baseline), to refine $a_0$, $i$ and the parallax.
\item Ultraviolet photometry tests the hot-stripped-companion class (B), which the spectra limit only under an assumed He\,{\sc ii} strength (Sect.~\ref{sec:ss}). It does not test cool companions, because an inner A/F pair is cooler than the B star. No ultraviolet archive covers the position (Sect.~\ref{sec:data}). Swift/UVOT UVW2/UVM2 at $\sim$500\,s would suffice. With NUV $\approx$\visNUVlo--\visNUVhi\,AB for $A_V\approx\sedAvSingle$--\AVhot, the B star is near the coincidence-loss regime, so a small hardware window is advisable.
\end{enumerate}

\section{Conclusions}\label{sec:concl}
\gaia\ DR4 shows that the pulsating B6\,V star \bhoi\ has a \Porb-d companion. For a main-sequence host ($M_1=\Mone\,\msun$) it weighs $\MtwoA\,\msun$ (statistical; $^{+\sysBiasUp}_{-\sysMoneDown}\,\msun$ systematic), with a statistical $3\sigma$ lower limit of \MtwoAthreelo\,$\msun$ (\MtwoComboThreeLo\,$\msun$ with a 30-$\mu$as zero-point error and DPAC's $M_1$). If it is dark, the $3\sigma$ bounds on $f_M$ and $M_1$ imply floors whose arithmetic is proved in Lean. They are $M_2\geq\certIso\,\msun$ for the isochrone host, $\geq\certGrav\,\msun$ for any host the measured gravity allows, and $\geq\certAny\,\msun$ for any host. The gravity floor, not the any-host one (\fMthreeloStack\,$\msun$ for stacked pessimistic parallax errors), excludes a neutron star. For the DR4 $a_0/\varpi$, the bound $\kappa\leq1$ caps the inclination at $\iMaxKappaMed^\circ$ for the median $K$ ($\iMaxKappa^\circ$ for a $3\sigma$-high $K$), so a higher inclination cannot lower the parallax-free mass.

We measure the same RV amplitude in \nLines\ separate lines. The five He\,{\sc i} lines that DPAC did not use give $K=\KnonDPAC\pm\KnonDPACerr\,\kms$ for the DR4 orbital shape, or $\pm\KnonDPACjk$ by jackknife, and a second code gives $\rviK\pm\rviKjk\,\kms$. Both match the $\KpredErr\,\kms$ predicted for a dark companion, and our cross-correlation gives $\kappa=\kappaOurs$. The RVs agree with the orbit's phase and scale for the DR4 period and shape. Without the single epoch near RV maximum the cross-correlation $K$ is \KccfJkLo\,$\kms$, and alone the RVs prefer a period of \rvoPbest\,d. The orbit also agrees with the DR2 and DR3 astrometry within \rhMaxZ$\sigma$ and keeps its full amplitude in every time slice of the DR4 data. Two archival RVs lie between the orbit's prediction and the systemic velocity and decide nothing.

No single MS star or pair, of equal or unequal masses, can make the photocentre orbit. Three companion stars, and a hot stripped star, would need a host \dexThree\,dex below the measured gravity, at $\geq5\sigma$ for our adopted error and at \sigJThreeS\ and \sigJStrFS$\sigma$ for 0.30\,dex. What light and gravity allow is a compact hierarchy of \famNlo\ to \famNhi\ dwarfs of \famMlo--\famMhi\,$\msun$ around a host of \famHostLo--\famHostHi\,$\msun$ whose gravity is \famDexLo--\famDexHi\,dex below the measured one. The 12 HERMES spectra exclude such hierarchies when they carry $\geq\famGbeta\%$ of the light. Injected with all their orbital motions, they are recovered at $\geq\hierGmin$ times the null scatter in every realisation. The spectra do not exclude seven or eight K or G dwarfs of \famSmLo--\famSmHi\,$\msun$ that carry \famSbetaLo--\famSbetaHi\% of the light, nor A-type stars of about 7500\,K broadened to $\sim$250\,$\kms$, which light and gravity disfavour at $\geq\mtWarmSig\sigma$.

With our stated priors the heuristic class score is $P({\rm BH})=\PBHk$--\PBHlaneOurs. Other single choices give \PBHrangeLo--\PBHrangeHi, a sceptical prior with these dwarfs as the alternative gives \PBHkSceptic, and all sceptical choices combined, with the same alternative, give \PBHcombK. The score still depends on the prior of the compact multiple and of a wrong orbit. On this evidence \bhoi\ is a probable black hole. Its mass is 8.5\,$\msun$ only if the host is the main-sequence star that its spectrum, gravity, rotation and pulsations indicate, and if the DR4 parallax correction holds. If the host were instead an undermassive stripped star, the dark companion would weigh \stripMa--\stripMc\,$\msun$ and would still most likely be a black hole, but the `young' host and the 8.5-$\msun$ mass would not hold.

For the main-sequence host, the system's height of \zgal\,pc and its motion favour a velocity change of $\approx$\kickDv\,$\kms$ about \kickTkick\,Myr ago, if young B stars have a vertical velocity dispersion near 6\,$\kms$. This is consistent with the recoil that the orbit allows if its eccentricity was set when the black hole formed, but a recoil from mass loss without a kick, or ejection from the birth cluster, is not excluded (Sect.~\ref{sec:disc}).

DPAC identified the candidate, took the spectra and first plotted the RVs against the astrometric prediction. \citet{Qi2026} chose the node, fitted $\gamma$ and quantified the residuals. The RV amplitude and the second-spectrum limits still rest on DPAC's spectra, the period rests on \gaia\ alone, and the parallax significance is below the DR3 threshold (Sect.~\ref{sec:astro}). Full-orbit RVs from an independent spectrograph through the periastra of \nextPeriB\ and \nextPeriC, ultraviolet photometry and \gaia\ DR5 will confirm or refute it.

\let\internallinenumbers\relax
\begin{acknowledgments}
This work uses data from the ESA \gaia\ mission, processed by DPAC; the Mercator HERMES archive (KU Leuven); TESS (QLP light curves at MAST); ROSAT and LoTSS; the SDSS and LAMOST archives (LAMOST DR12); and the BOSZ and PARSEC model libraries. Software: Astropy \citep{Astropy2022}; Lean 4 and Mathlib.

\textit{AI and agentic systems.} This work was carried out with agentic AI systems under the author's direction. \textbf{Claude} (Anthropic; Claude Opus 5.5 and Claude Fable 5.2 via the Claude Code agent) wrote and ran the analysis code, queried the archives, made the figures and drafted the manuscript; the prose of this version was revised with Claude Opus 5.5. \textbf{Hyperspace}, an agentic operating system for AI agents developed by the author, provided the agent-swarm setting, including a shared research board that records findings, corrections and withdrawals with provenance. Independent AI referees (Claude Fable 5.2 and Claude Opus 5.5, and for this version also OpenAI Codex and Google Gemini) reviewed the manuscript. Agreement between AI systems is not independent scientific confirmation. All computations ran on the author's computers from public data. The author reviewed the results and takes full responsibility for them; AI systems are not authors. The author develops Hyperspace.
\end{acknowledgments}

\section*{Data availability}
All inputs are public: the \gaia\ DR4 \texttt{bh\_two\_body\_orbit} table, epoch astrometry and photometry \citep{GaiaDR4BH2026}; the Mercator HERMES archive spectra \citep{HermesArchive2026}; TESS QLP light curves \citep{Huang2020QLP}; 2MASS and AllWISE photometry; the BOSZ and PARSEC model grids. The analysis code, the derived result files, a data manifest and the script that generates every number in the text (numbers.tex) are released as version 3 of the Zenodo record \url{https://doi.org/10.5281/zenodo.25082949}, a DOI that always points to the latest version. Small inputs are included and large public inputs are listed by query or URL. The archive also holds the Lean proofs and a one-file verifier that re-derives the main numbers and re-checks the certificates. This paper is arXiv:2612.21116. Versions 1 and 2 of the Zenodo record have the DOIs 10.5281/zenodo.25082950 and 10.5281/zenodo.25240195.

\bibliography{refs}{}
\bibliographystyle{aasjournal}
\end{document}

%% file: numbers.tex
\newcommand{\Porb}{141.57}
\newcommand{\Porberr}{0.09}
\newcommand{\ecc}{0.36}
\newcommand{\eccerr}{0.03}
\newcommand{\inc}{27.0}
\newcommand{\incerr}{3.3}
\newcommand{\azero}{0.440}
\newcommand{\azeroerr}{0.010}
\newcommand{\plxcat}{0.486}
\newcommand{\plxbias}{-0.053}
\newcommand{\plxcorr}{0.539}
\newcommand{\dist}{1857}
\newcommand{\zgal}{440}
\newcommand{\vpec}{8}
\newcommand{\signif}{43.9}
\newcommand{\gof}{2.58}
\newcommand{\fMastro}{3.62}
\newcommand{\fMthreelo}{2.56}
\newcommand{\MGzero}{-0.72}
\newcommand{\MGzeroerr}{0.12}
\newcommand{\AG}{0.95}
\newcommand{\Mone}{4.6^{+0.2}_{-0.4}}
\newcommand{\Monemed}{4.6}
\newcommand{\logL}{2.67}
\newcommand{\Rone}{3.0}
\newcommand{\Mspec}{4.1^{+2.5}_{-1.6}}
\newcommand{\loggspec}{4.09}
\newcommand{\vsini}{75}
\newcommand{\vsiniSys}{3}
\newcommand{\vbroadGaia}{331}
\newcommand{\vbroadGaiaErr}{128}
\newcommand{\veq}{166}
\newcommand{\Kours}{28.9^{+1.7}_{-1.7}}
\newcommand{\Kdpac}{29.4^{+2.8}_{-2.8}}
\newcommand{\kappaOurs}{1.06^{+0.16}_{-0.14}}
\newcommand{\kappaDpac}{1.04^{+0.18}_{-0.16}}
\newcommand{\jitOurs}{3.4}
\newcommand{\Mtwodyn}{7.8^{+2.0}_{-1.4}}
\newcommand{\Mtwodynthreelo}{4.4}
\newcommand{\gammaRV}{-33.3}
\newcommand{\gammaRVerr}{1.4}
\newcommand{\aobsAU}{0.82}
\newcommand{\aobsAUlo}{0.70}
\newcommand{\alumPairMoneFour}{0.36}
\newcommand{\alumSingleMoneFour}{0.23}
\newcommand{\tessSectors}{11}
\newcommand{\tessTopP}{0.926}
\newcommand{\tessTopAmp}{4.6}
\newcommand{\tessAmpEightP}{0.14}
\newcommand{\gaiaPhotRms}{3.6}
\newcommand{\gaiaPhotP}{8.47}
\newcommand{\vetErrScale}{1.63}
\newcommand{\vetRefitP}{141.5}
\newcommand{\vetRefitE}{0.37}
\newcommand{\vetRefitAzero}{0.440}
\newcommand{\vetAliasDchi}{1468}
\newcommand{\vetKdBIC}{328}
\newcommand{\vetRuweDRthree}{1.56}
\newcommand{\xrayUL}{32.8}
\newcommand{\xrayPredLo}{25.9}
\newcommand{\xrayPredHi}{30.9}
\newcommand{\mdotWindLo}{-12.5}
\newcommand{\mdotWindHi}{-10.7}
\newcommand{\riContrast}{7.1}
\newcommand{\riContrastOne}{8.8}
\newcommand{\riMassExcl}{0.75}
\newcommand{\nextPeriA}{2026 Dec 14}
\newcommand{\nextPeriB}{2027 May 5}
\newcommand{\nextPeriC}{2027 Sep 23}
\newcommand{\riSepAU}{557}
\newcommand{\plxSig}{74}
\newcommand{\plxSigNeeded}{141}
\newcommand{\logAge}{7.7}
\newcommand{\tessFmin}{0.6}
\newcommand{\tessFmax}{1.3}
\newcommand{\nDraws}{2\times10^5}
\newcommand{\gspPhotLo}{15\,800}
\newcommand{\gspPhotHi}{16\,100}
\newcommand{\specTeff}{15\,500}
\newcommand{\specLogg}{4.0}
\newcommand{\alumMaxGrav}{0.65}
\newcommand{\alumMaxGravBright}{0.68}
\newcommand{\PBHlaneOurs}{0.89}
\newcommand{\PBHaltOurs}{0.97}
\newcommand{\LRA}{0.006}
\newcommand{\LRB}{0.02}
\newcommand{\LRC}{0.03}
\newcommand{\LRD}{0.03}
\newcommand{\LREours}{0.09}
\newcommand{\LREdpac}{0.10}
\newcommand{\priLaneDark}{0.28}
\newcommand{\priLaneC}{0.35}
\newcommand{\priAltDark}{0.62}
\newcommand{\priAltC}{0.01}
\newcommand{\priA}{0.10}
\newcommand{\priB}{0.02}
\newcommand{\priD}{0.10}
\newcommand{\priE}{0.15}
\newcommand{\MtwoA}{8.5^{+0.7}_{-0.6}}
\newcommand{\MtwoAmed}{8.5}
\newcommand{\MtwoAthreelo}{6.8}
\newcommand{\MtwoAdpacMone}{8.0}
\newcommand{\MtwoAnobias}{10.3}
\newcommand{\MtwoAzpthirtylo}{6.2}
\newcommand{\sysMoneDown}{0.5}
\newcommand{\sysBiasUp}{1.8}
\newcommand{\MtwoRV}{8.4^{+0.6}_{-0.5}}
\newcommand{\KpredErr}{30.5^{+4.1}_{-4.0}}
\newcommand{\rmsOurs}{4.3}
\newcommand{\rmsDpac}{6.8}
\newcommand{\errMin}{0.7}
\newcommand{\errMax}{2.2}
\newcommand{\rvDiffMean}{0.9}
\newcommand{\rvDiffSd}{5.0}
\newcommand{\zpMetalSd}{0.7}
\newcommand{\lightLimit}{0.22}
\newcommand{\lightLimitHalf}{0.11}
\newcommand{\kappaTwoFive}{0.78}
\newcommand{\campLo}{17}
\newcommand{\campHi}{24}
\newcommand{\campFiveLo}{18}
\newcommand{\campFiveHi}{26}
\newcommand{\campFiveKpct}{5}
\newcommand{\loggNeedHalf}{3.18}
\newcommand{\loggNeedOne}{3.48}
\newcommand{\loggNeedOneHalf}{3.66}
\newcommand{\loggNeedTwo}{3.78}
\newcommand{\nsigHalf}{4.5}
\newcommand{\nsigOne}{3.0}
\newcommand{\nsigOneHalf}{2.2}
\newcommand{\nsigTwo}{1.5}
\newcommand{\pairFloor}{0.69}
\newcommand{\vcrit}{441}
\newcommand{\veqFracB}{38}
\newcommand{\prot}{0.92}
\newcommand{\irot}{27}
\newcommand{\arelMas}{0.68}
\newcommand{\lotssUL}{1.2}
\newcommand{\MtwoDPACcat}{8.09}
\newcommand{\MtwoDPAClo}{7.60}
\newcommand{\MtwoDPAChi}{8.57}
\newcommand{\twoMone}{7.84}
\newcommand{\ADPACmone}{3.92}
\newcommand{\PBHfloor}{0.79}
\newcommand{\PBHnokappa}{0.69}
\newcommand{\PBHsceptic}{0.61}
\newcommand{\PBHrangeLo}{0.61}
\newcommand{\PBHrangeHi}{0.97}
\newcommand{\postE}{0.04}
\newcommand{\postC}{0.03}
\newcommand{\errInflation}{1.28}
\newcommand{\kBICadd}{-1.4}
\newcommand{\photScanP}{0.29}
\newcommand{\KpredPct}{13}
\newcommand{\loggLo}{4.02}
\newcommand{\loggHi}{4.16}
\newcommand{\incPct}{11}
\newcommand{\arelAU}{1.3}
\newcommand{\MonemedB}{4.6}
\newcommand{\tessTopPshort}{0.93}
\newcommand{\sbtwoLimitNarrow}{0.15}
\newcommand{\sbtwoBroad}{0.40}
\newcommand{\aJointLo}{0.73}
\newcommand{\thrThree}{0.7}
\newcommand{\thrFour}{1.5}
\newcommand{\thrFive}{2.4}
\newcommand{\thrSix}{3.4}
\newcommand{\thrSeven}{4.5}
\newcommand{\thrEight}{5.6}
\newcommand{\thrSevenJ}{3.8}
\newcommand{\thrEightJ}{4.9}
\newcommand{\PinMax}{11}
\newcommand{\ainMaxRsun}{42}
\newcommand{\phaseFrac}{4.0}
\newcommand{\phaseFracDpac}{4.2}
\newcommand{\bestOffDays}{-2.6}
\newcommand{\iRefit}{27.4}
\newcommand{\MtwoKiDR}{7.8}
\newcommand{\iFive}{37}
\newcommand{\nsIFive}{2.9}
\newcommand{\iFiveHi}{45}
\newcommand{\iMaxKappa}{30}
\newcommand{\corrAI}{0.62}
\newcommand{\aShiftPct}{4}
\newcommand{\lamRV}{-35.6}
\newcommand{\lamErr}{0.8}
\newcommand{\rvsK}{22}
\newcommand{\rvsKerr}{23}
\newcommand{\rvsRms}{63}
\newcommand{\rvsN}{39}
\newcommand{\rvsNused}{27}
\newcommand{\heiiLim}{0.7}
\newcommand{\gspLogg}{4.25}
\newcommand{\flameM}{4.9}
\newcommand{\PBHcombLo}{0.29}
\newcommand{\quadP}{2.2}
\newcommand{\singleGainer}{0.58}
\newcommand{\quadPperp}{3.5}
\newcommand{\PinMaxPerp}{14}
\newcommand{\sigJThree}{5.1}
\newcommand{\sigJFour}{3.7}
\newcommand{\MtwoComboThreeLo}{5.8}
\newcommand{\sameNightDpac}{10.3}
\newcommand{\gaiaAmpEight}{3.1}
\newcommand{\gaiaAmpEightErr}{0.4}
\newcommand{\blsP}{1.22}
\newcommand{\blsDepth}{1.36}
\newcommand{\siScale}{0.78}
\newcommand{\mgScale}{1.06}
\newcommand{\faintCross}{0.5}
\newcommand{\gaiaAmpOrb}{0.15}
\newcommand{\gaiaAmpOrbErr}{0.56}
\newcommand{\KlineA}{32.3}
\newcommand{\KlineAerr}{2.7}
\newcommand{\KlineArms}{6.5}
\newcommand{\KlineB}{27.6}
\newcommand{\KlineBerr}{3.0}
\newcommand{\KlineBrms}{7.1}
\newcommand{\KlineC}{29.2}
\newcommand{\KlineCerr}{1.6}
\newcommand{\KlineCrms}{3.7}
\newcommand{\KlineD}{29.3}
\newcommand{\KlineDerr}{2.1}
\newcommand{\KlineDrms}{5.1}
\newcommand{\KlineE}{28.4}
\newcommand{\KlineEerr}{2.2}
\newcommand{\KlineErms}{5.3}
\newcommand{\KlineF}{29.8}
\newcommand{\KlineFerr}{2.9}
\newcommand{\KlineFrms}{6.9}
\newcommand{\KnonDPAC}{28.5}
\newcommand{\KnonDPACerr}{1.5}
\newcommand{\KnonDPACrms}{3.6}
\newcommand{\KsixLines}{28.7}
\newcommand{\KsixLineserr}{1.7}
\newcommand{\KccfDR}{27.8}
\newcommand{\KccfDRerr}{1.7}
\newcommand{\KccfDRrms}{4.1}
\newcommand{\KnonDPACoj}{29.5^{+1.6}_{-1.6}}
\newcommand{\kappaNonDPAC}{1.04^{+0.15}_{-0.14}}
\newcommand{\lineChi}{5.2}
\newcommand{\lineDof}{6}
\newcommand{\KlineMin}{24.0}
\newcommand{\KlineMax}{32.3}
\newcommand{\sigCommon}{2.7}
\newcommand{\rmsSingleLine}{6.0}
\newcommand{\rmsMeanLines}{3.6}
\newcommand{\rmsIndepExpect}{2.7}
\newcommand{\corrLines}{0.38}
\newcommand{\pairOneMin}{31}
\newcommand{\pairOneDiff}{-3.4}
\newcommand{\pairOneErr}{2.5}
\newcommand{\pairTwoMin}{56}
\newcommand{\pairTwoDiff}{0.6}
\newcommand{\pairTwoErr}{1.3}
\newcommand{\pairOneHeFour}{-10}
\newcommand{\pairOneMgTwo}{-11}
\newcommand{\slSlope}{-0.07}
\newcommand{\slVfiveSlope}{0.98}
\newcommand{\slVfiveCorr}{0.999}
\newcommand{\slStart}{0.001}
\newcommand{\ccfIter}{6}
\newcommand{\sigPool}{3.5}
\newcommand{\loggFitNorm}{0.05}
\newcommand{\loggFitTeff}{0.14}
\newcommand{\loggFitTot}{0.15}
\newcommand{\loggNormLo}{4.00}
\newcommand{\loggNormHi}{4.16}
\newcommand{\MspecThreeLoS}{0.49}
\newcommand{\MspecThreeLoBB}{0.96}
\newcommand{\alumMaxGravS}{0.70}
\newcommand{\nsigHalfS}{3.0}
\newcommand{\nsigOneS}{2.0}
\newcommand{\nsigOneHalfS}{1.4}
\newcommand{\nsigTwoS}{1.0}
\newcommand{\sigJThreeS}{4.1}
\newcommand{\sigJFourS}{2.9}
\newcommand{\sigJStrF}{5.6}
\newcommand{\sigJStrFS}{4.6}
\newcommand{\selfRbetaLo}{0.08}
\newcommand{\selfRbetaHi}{0.16}
\newcommand{\MtwoAthreeloInfl}{6.6}
\newcommand{\fMthreeloInfl}{2.44}
\newcommand{\MtwoAInfl}{8.5^{+0.7}_{-0.7}}
\newcommand{\campSigEp}{3.6}
\newcommand{\campSigK}{1.3}
\newcommand{\vzPlane}{28}
\newcommand{\vzNow}{3}
\newcommand{\gaiaPhotErr}{0.5}
\newcommand{\rvSpanD}{96}
\newcommand{\rvSpanCyc}{0.68}
\newcommand{\phaseSig}{1.1}
\newcommand{\vsiniLo}{71}
\newcommand{\vsiniHi}{78}
\newcommand{\KlineG}{24.0}
\newcommand{\KlineGerr}{2.8}
\newcommand{\KlineGrms}{6.7}
\newcommand{\KnonDPACjk}{2.1}
\newcommand{\KccfJk}{2.5}
\newcommand{\KccfJkLo}{25.9}
\newcommand{\KnonDPACjkLo}{27.0}
\newcommand{\KnonDPACjkHi}{29.4}
\newcommand{\lightLimitLines}{0.23}
\newcommand{\kappaTwoFiveLines}{0.77}
\newcommand{\MtwoGravS}{3.4}
\newcommand{\MtwoGravZp}{3.5}
\newcommand{\MtwoGravSZp}{2.9}
\newcommand{\fMthreeloZp}{2.14}
\newcommand{\scaleSlope}{1.002}
\newcommand{\scaleRms}{4.1}
\newcommand{\LRF}{0.19}
\newcommand{\priFlane}{0.03}
\newcommand{\priFalt}{0.02}
\newcommand{\postF}{0.02}
\newcommand{\sigJThreeSR}{4.1}
\newcommand{\sigJStrFSR}{4.4}
\newcommand{\MoneDPACup}{4.43}
\newcommand{\iMaxKappaMed}{25.5}
\newcommand{\irotErr}{2}
\newcommand{\nLines}{seven}
\newcommand{\sedLR}{0.22}
\newcommand{\sedDGKsLo}{0.18}
\newcommand{\sedDGKsHi}{0.26}
\newcommand{\sedDchiLo}{3.0}
\newcommand{\sedDchiHi}{7.0}
\newcommand{\sedAvSingle}{0.88}
\newcommand{\sedWres}{0.08}
\newcommand{\sedAfiveLo}{0.5}
\newcommand{\sedAfiveHi}{1.5}
\newcommand{\sedAvCompLo}{0.64}
\newcommand{\sedAvCompHi}{0.74}
\newcommand{\kGhot}{0.97}
\newcommand{\kBPhot}{1.15}
\newcommand{\kRPhot}{0.62}
\newcommand{\sedRedLo}{2.3}
\newcommand{\sedRedHi}{5.8}
\newcommand{\LRFlg}{0.85}
\newcommand{\tessHFamp}{0.88}
\newcommand{\tessHFf}{2.385}
\newcommand{\msSixMed}{5.5}
\newcommand{\msSevenMed}{3.9}
\newcommand{\msEightMed}{2.4}
\newcommand{\MoneThreeLo}{3.7}
\newcommand{\TpErrRV}{2.3}
\newcommand{\ratioOurs}{1.9}
\newcommand{\dexThree}{0.8}
\newcommand{\loggThree}{3.3}
\newcommand{\mThree}{0.6}
\newcommand{\dexFour}{0.64}
\newcommand{\mFour}{0.9}
\newcommand{\dexStr}{0.8}
\newcommand{\loggStr}{3.3}
\newcommand{\PBHnoFloor}{0.93}
\newcommand{\gammaSpread}{17}
\newcommand{\aobsNoBias}{0.90}
\newcommand{\dmagNoBias}{0.22}
\newcommand{\alumBrightHalf}{0.72}
\newcommand{\zamsMin}{0.95}
\newcommand{\hMstar}{1.1}
\newcommand{\hPquad}{2.2}
\newcommand{\hPpair}{0.43}
\newcommand{\hApair}{3.1}
\newcommand{\hRoche}{1.2}
\newcommand{\corrFive}{0.24}
\newcommand{\astroJitter}{0.021}
\newcommand{\tuweDR}{1.03}
\newcommand{\kappaFlo}{0.91}
\newcommand{\kappaFhi}{0.89}
\newcommand{\teLim}{0.10}
\newcommand{\teAedge}{0.9}
\newcommand{\teAi}{0.18}
\newcommand{\teImax}{19}
\newcommand{\tePone}{0.06}
\newcommand{\branchDchi}{1377}
\newcommand{\teMaxBand}{0.086}
\newcommand{\msSevenLoB}{2.0}
\newcommand{\msEightLoB}{0.5}
\newcommand{\tePall}{-5}
\newcommand{\ageLo}{25}
\newcommand{\ageHi}{79}
\newcommand{\ageMed}{50}
\newcommand{\mixOneNS}{4.7}
\newcommand{\mixTwoNS}{3.8}
\newcommand{\mixThreeLo}{1.3}
\newcommand{\mixThreeHi}{2.9}
\newcommand{\wOneThree}{-0.13}
\newcommand{\wOneThreeErr}{0.17}
\newcommand{\wFourLim}{2.4}
\newcommand{\omegaDR}{186.15}
\newcommand{\omegaDRerr}{10.90}
\newcommand{\OmegaDR}{166.73}
\newcommand{\OmegaDRerr}{8.24}
\newcommand{\omegaRV}{6.15}
\newcommand{\OmegaRV}{346.73}
\newcommand{\TpDR}{54.51}
\newcommand{\TpDRerr}{1.93}
\newcommand{\TpMJD}{57990.89}
\newcommand{\fMthreeloStack}{2.07}
\newcommand{\kappaLRFlo}{1.5}
\newcommand{\kappaLRFhi}{1.8}
\newcommand{\essDark}{25}
\newcommand{\essFree}{52}
\newcommand{\heiExLo}{30}
\newcommand{\heiExHi}{56}
\newcommand{\heiExLoHot}{18}
\newcommand{\heiExHiHot}{39}
\newcommand{\heiMgObs}{4.0}
\newcommand{\heiMgMod}{2.7}
\newcommand{\AGcolWC}{0.96}
\newcommand{\AGcolCCM}{1.05}
\newcommand{\AGsed}{0.85}
\newcommand{\extdMone}{0.1}
\newcommand{\extdMtwo}{0.1}
\newcommand{\AVhot}{0.98}
\newcommand{\visNUVlo}{13.1}
\newcommand{\visNUVhi}{13.4}
\newcommand{\stripMa}{4.5}
\newcommand{\stripMb}{5.2}
\newcommand{\stripMc}{6.3}
\newcommand{\stripFa}{3.4}
\newcommand{\stripFb}{4.0}
\newcommand{\stripFc}{5.0}
\newcommand{\ssFlo}{9.1}
\newcommand{\ssFhi}{42}
\newcommand{\ssZfgHi}{1.2}
\newcommand{\ssLimLo}{0.5}
\newcommand{\ssLimHi}{2.6}
\newcommand{\ssFfour}{6.0}
\newcommand{\ssNnull}{378}
\newcommand{\ssNeffLo}{12}
\newcommand{\ssNeffHi}{27}
\newcommand{\ssSdErr}{22}
\newcommand{\ssNullMax}{2.7}
\newcommand{\ssKa}{7.8}
\newcommand{\ssKb}{5.1}
\newcommand{\ssKc}{3.4}
\newcommand{\ssAa}{19.2}
\newcommand{\ssAb}{11.2}
\newcommand{\ssAc}{9.5}
\newcommand{\ssAext}{4.5}
\newcommand{\ssAextObs}{-2.9}
\newcommand{\ssFaintLo}{6.7}
\newcommand{\ssFaintHi}{13.3}
\newcommand{\ssMpHalfLo}{7.9}
\newcommand{\ssMpHalfHi}{16.3}
\newcommand{\ssMpOneLo}{5.5}
\newcommand{\ssMpOneHi}{11.2}
\newcommand{\ssHotZlo}{0.6}
\newcommand{\ssHotZhi}{3.1}
\newcommand{\ssHotInLo}{0.7}
\newcommand{\ssHotInHi}{3.4}
\newcommand{\ssWarmC}{10.9}
\newcommand{\skyAmpA}{2.8}
\newcommand{\skyZA}{7.1}
\newcommand{\skyAmpB}{0.3}
\newcommand{\skyZB}{3.0}
\newcommand{\hierN}{20}
\newcommand{\hierFmin}{8.0}
\newcommand{\hierFmpMin}{5.9}
\newcommand{\hierGmin}{5.5}
\newcommand{\hierKlo}{2.4}
\newcommand{\hierKhi}{5.3}
\newcommand{\hierKfrac}{35}
\newcommand{\hierPone}{0.49}
\newcommand{\hierPtwo}{2.3}
\newcommand{\hierPthree}{11}
\newcommand{\hierVone}{175}
\newcommand{\hierVtwo}{132}
\newcommand{\hierVthree}{99}
\newcommand{\hierVrot}{118}
\newcommand{\heiiEWlo}{35}
\newcommand{\heiiEWhi}{52}
\newcommand{\heiiBetaLo}{3.5}
\newcommand{\heiiBetaHi}{17}
\newcommand{\rviK}{29.2}
\newcommand{\rviKjk}{2.9}
\newcommand{\rviKform}{1.8}
\newcommand{\rviZ}{0.3}
\newcommand{\rviKmarg}{29.0^{+2.8}_{-3.3}}
\newcommand{\rviKappa}{1.05}
\newcommand{\rviCover}{58}
\newcommand{\rviSd}{1.4}
\newcommand{\rviKpred}{30.5}
\newcommand{\rviKpredErr}{4.0}
\newcommand{\rhMaxZ}{1.8}
\newcommand{\rhChiOrb}{4.9}
\newcommand{\rhChiNo}{15.0}
\newcommand{\rhDof}{6}
\newcommand{\rhEpsObs}{0.271}
\newcommand{\rhEpsPred}{0.273}
\newcommand{\rhEpsLo}{0.245}
\newcommand{\rhEpsHi}{0.308}
\newcommand{\otsDRtwo}{0.968}
\newcommand{\otsDRtwoErr}{0.026}
\newcommand{\otsDRthree}{0.990}
\newcommand{\otsDRthreeErr}{0.021}
\newcommand{\otsAfter}{0.999}
\newcommand{\otsAfterErr}{0.019}
\newcommand{\otsN}{81}
\newcommand{\otsNall}{95}
\newcommand{\bossPhase}{0.85}
\newcommand{\bossPred}{-19.0}
\newcommand{\bossPredLo}{-22.2}
\newcommand{\bossPredHi}{-15.7}
\newcommand{\bossOff}{13}
\newcommand{\bossZconst}{0.7}
\newcommand{\bossZorb}{1.1}
\newcommand{\lamPhase}{0.21}
\newcommand{\lamPred}{-39.6}
\newcommand{\lamPredLo}{-41.5}
\newcommand{\lamPredHi}{-37.7}
\newcommand{\lamOffGamma}{-7.4}
\newcommand{\lamZorbQi}{1.9}
\newcommand{\lamZgamQi}{2.3}
\newcommand{\arpGamma}{-32.2}
\newcommand{\bossPipe}{-18.2}
\newcommand{\bossPipeErr}{2.1}
\newcommand{\bossExp}{730}
\newcommand{\bossMJD}{60659.253}
\newcommand{\certIso}{6.38}
\newcommand{\certGrav}{3.94}
\newcommand{\certAny}{2.57}
\newcommand{\certGravTwo}{3.94}
\newcommand{\certGravM}{0.95}
\newcommand{\certKone}{2.05}
\newcommand{\certKtwo}{0.57}
\newcommand{\certKthree}{0.33}
\newcommand{\certKoneR}{1.29}
\newcommand{\certKtwoR}{0.36}
\newcommand{\certKthreeR}{0.21}
\newcommand{\certLim}{0.14}
\newcommand{\mtTeLo}{6100}
\newcommand{\mtTeHi}{6900}
\newcommand{\mtMlo}{1.1}
\newcommand{\mtMhi}{1.4}
\newcommand{\mtBetaLo}{7}
\newcommand{\mtBetaHi}{8}
\newcommand{\mtWarmBetaLo}{12}
\newcommand{\mtWarmBetaHi}{33}
\newcommand{\mtWarmSig}{2.8}
\newcommand{\mtWarmSigS}{2.2}
\newcommand{\mtWarmDex}{0.43}
\newcommand{\mtHotBetaLo}{21}
\newcommand{\mtHotBetaHi}{55}
\newcommand{\mtHotSig}{5.5}
\newcommand{\mtHotSigS}{4.7}
\newcommand{\mtHotDex}{0.70}
\newcommand{\mtHotMone}{0.5}
\newcommand{\ssHotA}{14.9}
\newcommand{\ssHotB}{11.3}
\newcommand{\hkNlowWord}{eight}
\newcommand{\hkNmedWord}{eleven}
\newcommand{\hkMlow}{0.85}
\newcommand{\hkBetaLow}{2.2}
\newcommand{\hkMmed}{0.77}
\newcommand{\hkPin}{0.11}
\newcommand{\hkPcontact}{0.26}
\newcommand{\periErrB}{2.4}
\newcommand{\periErrC}{2.5}
\newcommand{\PBHv}{0.91}
\newcommand{\LRFk}{0.71}
\newcommand{\PBHk}{0.85}
\newcommand{\PBHkSceptic}{0.43}
\newcommand{\PBHcombK}{0.24}
\newcommand{\famNlo}{6}
\newcommand{\famNhi}{8}
\newcommand{\famMlo}{0.75}
\newcommand{\famMhi}{1.25}
\newcommand{\famBetaLo}{1}
\newcommand{\famBetaHi}{13}
\newcommand{\famHostLo}{1.6}
\newcommand{\famHostHi}{2.8}
\newcommand{\famDexLo}{0.11}
\newcommand{\famDexHi}{0.36}
\newcommand{\famKm}{0.85}
\newcommand{\famKbeta}{2.2}
\newcommand{\famKsig}{1.2}
\newcommand{\famKsigS}{0.8}
\newcommand{\famKhost}{2.4}
\newcommand{\famKlogg}{3.87}
\newcommand{\famGbeta}{5.8}
\newcommand{\famFbeta}{9.0}
\newcommand{\lamLogg}{4.25}
\newcommand{\lamLoggLo}{4.00}
\newcommand{\lamLoggHi}{4.46}
\newcommand{\lamLoggMinAll}{3.92}
\newcommand{\lamLoggCold}{4.17}
\newcommand{\lamLoggHot}{4.33}
\newcommand{\rhChiOrbCov}{5.1}
\newcommand{\rhChiNoCov}{39.1}
\newcommand{\plxDRtwo}{0.433}
\newcommand{\plxDRtwoErr}{0.037}
\newcommand{\plxDRthree}{0.421}
\newcommand{\plxDRthreeErr}{0.026}
\newcommand{\rhPlxZ}{1.8}
\newcommand{\rhPlxObs}{0.103}
\newcommand{\rhPlxPred}{0.025}
\newcommand{\MtwoPlxDRthree}{13.6}
\newcommand{\halbFactor}{1.9}
\newcommand{\halbPneed}{271}
\newcommand{\plxSigDRfour}{26}
\newcommand{\rvoPbest}{101}
\newcommand{\rvoChi}{2.5}
\newcommand{\rvoDof}{6}
\newcommand{\rvoPlo}{47}
\newcommand{\rvoPloHi}{53}
\newcommand{\rvoPgap}{94}
\newcommand{\rvoDchiDR}{5.0}
\newcommand{\rvoPcirc}{101}
\newcommand{\rvoDchiCirc}{0.6}
\newcommand{\vzPlaneBlo}{22}
\newcommand{\recoilV}{13}
\newcommand{\recoilLo}{12}
\newcommand{\recoilHi}{15}
\newcommand{\recoilDm}{4.7}
\newcommand{\cnCratio}{0.97}
\newcommand{\cnCerr}{0.20}
\newcommand{\cnNlim}{45}
\newcommand{\cnNfac}{9}
\newcommand{\cnNew}{-15}
\newcommand{\cnNerr}{10}
\newcommand{\lamOurs}{-32.3}
\newcommand{\lamOursErr}{2.1}
\newcommand{\lamOursB}{-35.0}
\newcommand{\lamOursBErr}{3.4}
\newcommand{\lamNwin}{11}
\newcommand{\lamPipe}{-14.5}
\newcommand{\lamPipeErr}{2.0}
\newcommand{\lamZqi}{1.5}
\newcommand{\lamWinSd}{10}
\newcommand{\lamOursMed}{-35.1}
\newcommand{\lamZorb}{2.6}
\newcommand{\lamZgamma}{0.0}
\newcommand{\kickCross}{26.6}
\newcommand{\kickVz}{24.6}
\newcommand{\kickVzLo}{23.8}
\newcommand{\kickVzHi}{25.4}
\newcommand{\kickPbirth}{0.15}
\newcommand{\kickLnLR}{4.7}
\newcommand{\kickLR}{100}
\newcommand{\kickLnBl}{4.1}
\newcommand{\kickLnEj}{4.1}
\newcommand{\kickNrob}{23}
\newcommand{\kickRobLo}{4.0}
\newcommand{\kickRobHi}{6.8}
\newcommand{\kickLRszNine}{2}
\newcommand{\kickLRwalkLo}{7}
\newcommand{\kickLRwalkHi}{19}
\newcommand{\kickLRold}{2}
\newcommand{\kickDv}{30}
\newcommand{\kickDvLo}{18}
\newcommand{\kickDvHi}{41}
\newcommand{\kickW}{41}
\newcommand{\kickWlo}{18}
\newcommand{\kickWhi}{176}
\newcommand{\kickVsys}{27}
\newcommand{\kickVsysLo}{11}
\newcommand{\kickVsysHi}{116}
\newcommand{\kickBranch}{79}
\newcommand{\kickTkick}{27}
\newcommand{\kickAge}{33}
\newcommand{\kickTkickOld}{90}
\newcommand{\kickTprogLo}{3}
\newcommand{\kickTprogHi}{10}
\newcommand{\PorbShort}{141.6}
\newcommand{\incShort}{27}
\newcommand{\PBHlrEthree}{0.81}
\newcommand{\PBHlrEone}{0.62}
\newcommand{\PBHlrFone}{0.83}
\newcommand{\vaRevMone}{18}
\newcommand{\vaFloorA}{4.00}
\newcommand{\vaFloorB}{4.47}
\newcommand{\vaFloorC}{5.09}
\newcommand{\vaRnb}{3.3}
\newcommand{\vaEight}{0.6}
\newcommand{\vaEightNb}{1.8}
\newcommand{\vaThreeNb}{6.4}
\newcommand{\vaMinNms}{8}
\newcommand{\vaKapMarg}{0.78}
\newcommand{\vaDynMarg}{4.3}
\newcommand{\vaJitMarg}{3.1}
\newcommand{\vaKbootLo}{25.4}
\newcommand{\vaKbootHi}{31.3}
\newcommand{\vaKapBoot}{0.76}
\newcommand{\vaDynBoot}{3.5}
\newcommand{\famSmLo}{0.75}
\newcommand{\famSmHi}{1.00}
\newcommand{\famSbetaLo}{1}
\newcommand{\famSbetaHi}{5}
\newcommand{\famShostLo}{1.8}
\newcommand{\famShostHi}{2.7}
\newcommand{\famSdex}{0.16}
\newcommand{\famSsig}{0.8}
\newcommand{\famSm}{0.95}
\newcommand{\famSbeta}{4.1}
\newcommand{\famSN}{8}
\newcommand{\famGm}{1.00}
\newcommand{\hierLgBeta}{4.1}
\newcommand{\hierLgEdgeLo}{4.7}
\newcommand{\hierLgEdgeHi}{4.9}
\newcommand{\hierLgEdgeFrac}{25}
\newcommand{\hierLnBeta}{3.0}
\newcommand{\hierLnLo}{3.1}
\newcommand{\hierLnHi}{6.3}
\newcommand{\hierLgObs}{0.8}
\newcommand{\hierSevBeta}{5.1}
\newcommand{\hierSevMin}{4.4}
\newcommand{\hierSevFrac}{75}
\newcommand{\hierSevTwoFifty}{5.2}
\newcommand{\hierSevFiveBeta}{6.5}
\newcommand{\hierSevFiveMin}{5.9}
\newcommand{\famSixBeta}{6.7}

%% file: rvtable.tex
61179.1822 & 0.521 & $-44.6$ & 1.7 & 3.8 & 25 & $-41.0\pm5.1$ \\
61179.2036 & 0.521 & $-48.0$ & 1.7 & 3.8 & 24 & $-51.3\pm4.9$ \\
61183.2159 & 0.549 & $-48.9$ & 1.8 & 3.9 & 24 & $-47.7\pm4.7$ \\
61184.2012 & 0.556 & $-56.0$ & 1.8 & 3.9 & 24 & $-56.0\pm4.6$ \\
61185.2003 & 0.563 & $-50.9$ & 2.2 & 4.1 & 19 & $-62.5\pm6.3$ \\
61239.1891 & 0.945 & $6.0$ & 1.0 & 3.6 & 41 & $8.3\pm4.6$ \\
61251.0279 & 0.028 & $-3.3$ & 1.0 & 3.6 & 42 & $-9.1\pm4.0$ \\
61258.0958 & 0.078 & $-11.4$ & 1.5 & 3.7 & 29 & $-14.7\pm4.6$ \\
61263.1214 & 0.114 & $-22.6$ & 1.1 & 3.6 & 39 & $-19.4\pm4.0$ \\
61263.1600 & 0.114 & $-22.0$ & 0.7 & 3.5 & 60 & $-14.9\pm3.7$ \\
61268.1773 & 0.149 & $-28.5$ & 1.0 & 3.6 & 44 & $-32.6\pm3.6$ \\
61275.2119 & 0.199 & $-39.9$ & 0.9 & 3.5 & 49 & $-40.6\pm3.2$ \\

%% file: multtable.tex
1 & 0.3 & 2.96 & 10.3 & 9.1 & 19.2 & 17.7 \\
2 & 0.4 & 3.08 & 7.1 & 6.1 & 15.1 & 13.4 \\
3 & 0.6 & 3.29 & 5.1 & 4.1 & 12.0 & 10.1 \\
4 & 0.9 & 3.45 & 3.7 & 2.9 & 9.5 & 7.6 \\
5 & 1.4 & 3.61 & 2.6 & 2.0 & 7.4 & 5.5 \\
6 & 1.9 & 3.75 & 1.8 & 1.3 & 5.5 & 3.6 \\
7 & 2.5 & 3.87 & 1.1 & 0.8 & 3.9 & 2.0 \\
8 & 3.1 & 3.98 & 0.6 & 0.4 & 2.4 & 0.5 \\

%% file: sstable.tex
F/G dwarfs & 6000 & 7.5 & 20 & $-0.2$ & 42.3 & 0.5 & excl. \\
 & 6000 & 7.5 & 75 & $0.5$ & 22.1 & 1.2 & excl. \\
 & 6000 & 7.5 & 150 & $0.8$ & 14.5 & 2.1 & excl. \\
 & 6000 & 7.5 & 250 & $0.6$ & 10.9 & 2.6 & excl. \\
 & 6000 & 7.5 & 400 & $-0.2$ & 6.0 & 3.6 & excl. \\
 & 6500 & 7.5 & 75 & $1.2$ & 19.5 & 1.7 & excl. \\
 & 6500 & 7.5 & 150 & $1.2$ & 12.5 & 2.8 & excl. \\
 & 6500 & 7.5 & 250 & $1.1$ & 9.1 & 3.9 & excl. \\
 & 6000 & 4.5 & 75 & $0.4$ & 13.3 & 1.2 & excl. \\
 & 6000 & 4.5 & 150 & $0.8$ & 8.8 & 2.1 & excl. \\
 & 6000 & 4.5 & 250 & $0.5$ & 6.7 & 2.6 & excl. \\
 & 6000$^{a}$ & 7.5 & 75 & $0.5$ & 11.2 & 2.4 & excl. \\
 & 6000$^{a}$ & 7.5 & 150 & $0.8$ & 7.4 & 4.3 & excl. \\
 & 6000$^{a}$ & 7.5 & 250 & $0.6$ & 5.5 & 5.3 & excl. \\
A stars & 7500 & 10 & 75 & $1.8$ & 20.0 & 2.6 & excl. \\
 & 7500 & 10 & 150 & $2.6$ & 15.6 & 4.3 & excl. \\
 & 7500 & 10 & 250 & $3.0$ & 10.9 & 7.7 & inconcl. \\
 & 7500 & 16 & 250 & $3.1$ & 15.8 & 7.6 & inconcl. \\
 & 7500 & 16 & 400 & $2.2$ & 10.3 & 10.2 & excl. \\
 & 8500 & 12 & 75 & $0.8$ & 19.2 & 2.5 & excl. \\
 & 8500 & 12 & 150 & $0.6$ & 11.2 & 4.1 & excl. \\
 & 8500 & 12 & 250 & $2.5$ & 9.5 & 9.3 & excl. \\
 & 8500 & 21 & 250 & $2.5$ & 14.9 & 9.3 & excl. \\
 & 8500 & 21 & 400 & $1.0$ & 11.3 & 8.2 & excl. \\
K dwarfs & 5000 & 2.2 & 75 & $-0.7$ & 7.8 & 0.8 & excl. \\
 & 5000 & 2.2 & 150 & $-0.5$ & 5.1 & 1.2 & excl. \\
 & 5000 & 2.2 & 250 & $-0.8$ & 3.4 & 1.6 & inconcl. \\